\documentclass[
preprintnumbers,
 amsmath,amssymb,
 aps,
]{revtex4-2}

\usepackage{graphicx}
\usepackage{eso-pic}
\usepackage{dcolumn}
\usepackage{bm}
\usepackage[hidelinks]{hyperref}
\usepackage[mathlines]{lineno}
\usepackage{subcaption}

\usepackage{wrapfig}

\usepackage{xcolor}

\newcommand{\byline}[3]{{\centering\textit{#1 (#2), residency at #3}\par}\medskip}

\begin{document}

\title{\texorpdfstring{\rule{0pt}{4.5cm}}{}%
$\mu$CATALYST 2026 Report: Summer Accelerator Physics Traineeship \\ for Muon Collider Challenges}

\newcommand{\aff}[1]{\textsuperscript{#1}}
\newcommand{\group}[2]{\textsc{\small #1}\\[1.5ex]
  \parbox{0.9\textwidth}{\centering #2}}
\author{%
  \group{Authors}{%
    Ruaa Alharthy\aff{1},
    Rosalyn Beckwith\aff{2},
    Shek Hong Perseus Chan\aff{3},
    Olivia Clark\aff{4},
    Cici Hanna\aff{5},
    Hannah Isaac\aff{6},
    Sophia Morton\aff{7,8},
    Prateek Rao\aff{1},
    Caroline Riggall\aff{4},
    Peyton Robertson\aff{8}} \\[3ex]
  \group{Editors}{%
    Sridhara Dasu\aff{1},
    Lawrence Lee\aff{4}} \\[3ex]
  \group{Supervisors}{%
    Artur Apresyan\aff{9},
    Niels Bidault\aff{3},
    Stephen Brooks\aff{10},
    Sridhara Dasu\aff{1},
    Ankur Dhar\aff{7},
    Spencer Gessner\aff{7},
    Mike Hedges\aff{9},
    Lawrence Lee\aff{4},
    Tianhuan Luo\aff{11},
    Vasiliy Morozov\aff{12},
    Emilio Nanni\aff{7},
    Dave Neuffer\aff{9},
    Toyoko Orimoto\aff{2},
    Emma Snively\aff{7},
    Christopher Tully\aff{5},
    Katsuya Yonehara\aff{9}} \\[5ex]
  \parbox{0.9\textwidth}{\centering\scriptsize
    \aff{1}University of Wisconsin--Madison 
    \aff{2}Northeastern University 
    \aff{3}University of Hawai\kern0.05em`i at M\=anoa 
    \aff{4}University of Tennessee, Knoxville 
    \aff{5}Princeton University 
    \aff{6}Wellesley College 
    \aff{7}SLAC National Accelerator Laboratory 
    \aff{8}Stanford University 
    \aff{9}Fermi National Accelerator Laboratory
    \aff{10}Brookhaven National Laboratory 
    \aff{11}Lawrence Berkeley National Laboratory 
    \aff{12}Oak Ridge National Laboratory} \\[4ex]
}

\date{\today}

\begin{abstract}
To address some of the technical challenges behind building a future 10-TeV-scale muon collider, the US Muon Collider Collaboration ran a summer traineeship, sending students from across the US to five DOE national labs for up to 3 months. During these residencies, nine students were funded to work on key parts of the accelerator design, in close collaboration with local lab supervisors, working with lab supervisors on proton bunch compression, pion capture, ionization cooling lattices, RF cavity powering and breakdown, fast-timing beam instrumentation, and beam–beam effects. This report summarizes each project and its results.
\end{abstract}

\AddToShipoutPictureFG*{%
  \put(\LenToUnit{\dimexpr\paperwidth-4.5cm\relax},
       \LenToUnit{\dimexpr\paperheight-1.5cm\relax}){%
    \raisebox{-\height}{\includegraphics[width=3cm]{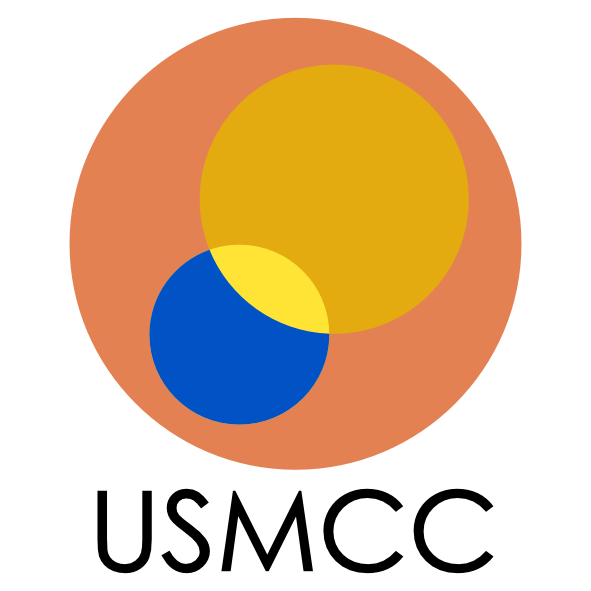}}}}

\maketitle

\section{Introduction}
\label{sec:intro}

Multiple recent national reports identify a future muon collider as a promising tool to reach the 10 TeV interaction scale and beyond~\cite{NationalAcademiesofSciencesEngineeringandMedicine:2025bix,P5:2023wyd}. Building such a collider would pose significant technical challenges, largely due to the muon's short 2.2~$\mu$s proper lifetime. A muon beam would be rapidly decaying, and the most pressing technological challenges center around the preparation and manipulation of a short-lived beam~\cite{Gourlay:2026fiy}. These accelerator physics challenges require specific expertise, some of which only exist at the intersection between accelerator and particle physics. The recent National Academies report~\cite{NationalAcademiesofSciencesEngineeringandMedicine:2025bix}, in particular, noted that the growing demand for an accelerator physics workforce to drive the future of accelerator-based science, industry, and medicine is on track to exceed the training capacity by a factor of 3 to 4.

To help address this workforce shortfall, in the summer of 2026, the US Muon Collider Collaboration (USMCC), with support from the US Department of Energy (DOE), ran a traineeship program pairing university graduate and undergraduate students with accelerator physics mentors at DOE national labs. To facilitate in-person interactions, and in some cases direct operational or hardware experience, this ``$\mu$CATALYST'' program funded the travel of these students to their host labs for periods of up to three months.

The nominal accelerator complex concept for a muon collider requires a few MW proton beam with ns-scale bunches incident on a target for charged pion production. These pions are captured and subsequently decay to a diffuse muon beam. To achieve high luminosity at the eventual collision, this muon beam must go through a ``cooling'' (\emph{i.e.} emittance reduction) stage before being rapidly accelerated to high energies and collided. $\mu$CATALYST projects aimed to address accelerator technology challenges in this design and those of a dedicated cooling demonstration experiment that may be a necessary pre-collider risk mitigation step.

Nine students from six universities participated in residencies at five national labs: Fermilab (FNAL), Oak Ridge National Lab (ORNL), SLAC, Berkeley National Lab (LBNL), and Brookhaven National Lab (BNL). 
Projects ranged from beam phase-space manipulation and measurement to high-power targetry studies, from pion capture to detailed RF studies, and are described in this document.

\section{Pion Yield Optimization with Solenoidal Capture for a Muon Collider Demonstrator}\label{sec:alharthy}
\byline{Ruaa Alharthy}{University of Wisconsin--Madison}{Fermilab}

The goal of a muon collider demonstrator is to experimentally establish muon cooling. The pion capture optimization is therefore aimed at maximizing the yield of useful muons available to that experiment, within a realistic 8~GeV Fermilab-based configuration. This report continues work begun in summer 2025, which explored the influence of target geometry on pion and muon production~\cite{Al-Harthy:2026jki}. Here, that work is extended to the capture system itself by studying how target material and magnetic field strength affect the pion yield and phase space. 

A solenoid is used for capture because it collects pions over a wide angular range and transports both charge signs simultaneously. This choice introduces several challenges: pion production depends on the target material and geometry, the resulting beam has broad energy and time spread, and radiation load on the coils introduces displacements per atom (DPA) and quench risks. Here, I investigate two aspects of the capture system. First, I examine the hadronic interactions that produce pions in the target, which will inform the target geometry design. Second, I optimize the magnetic field topology for the desired pion yield and phase-space configuration to be transported to the next stage of the demonstrator.

The current FLUKA~\cite{fluka1,fluka2,flair} model consists of 1,000,000 8~GeV protons incident on a target one interaction length long with a radius of 0.15~cm, located at the center of a 150~cm long solenoid of 70~cm radius. The solenoid is followed by a 30~cm radius and 300~cm long beam pipe. Four invisible scoring detectors are placed at the end of the solenoid and 100~cm, 200~cm, and 300~cm downstream. Magnetic field maps spanning 0--10~T were generated with G4beamline and used in the simulations. The goal is to test the effect of material and magnetic field strength on the pion yield and phase space.

\begin{figure}[htbp]
    \centering
    \includegraphics[width=0.8\linewidth]{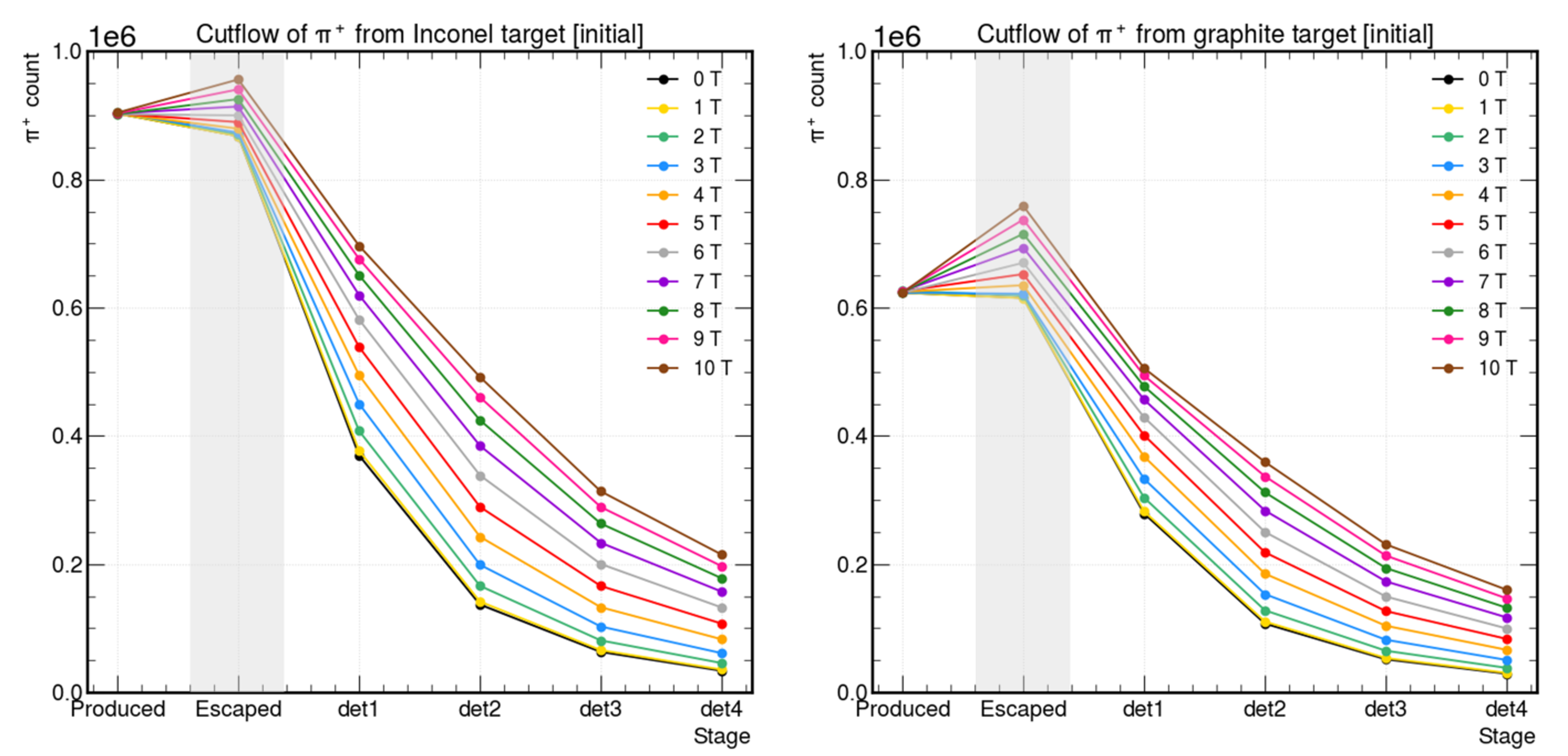}
    \caption{Yield evolution of $\pi^+$ particles as they traverse through the simulation setup, from production inside the target, through escape from the target, to detectors 1 through 4 as they leave the solenoid and drift through the beam pipe. Left: Inconel (Nickel-Chromium Alloy) target. Right: graphite target.}
    \label{fig:ruaa-yield-evolution}
\end{figure}

Fig.~\ref{fig:ruaa-yield-evolution} summarizes the yield evolution of pions that are produced in Inconel and graphite targets at different magnet field strengths. The pions are produced inside the target, escape it, and are then recorded by the downstream invisible detectors. As expected, the pion yield is higher for Inconel, which is denser than graphite. However, in the shaded region, the yield of pions escaping the targets depends on the magnetic field strength, which was unexpected. This behavior is currently under investigation.

\begin{figure}[htbp]
    \centering
    \includegraphics[width=0.9\linewidth]{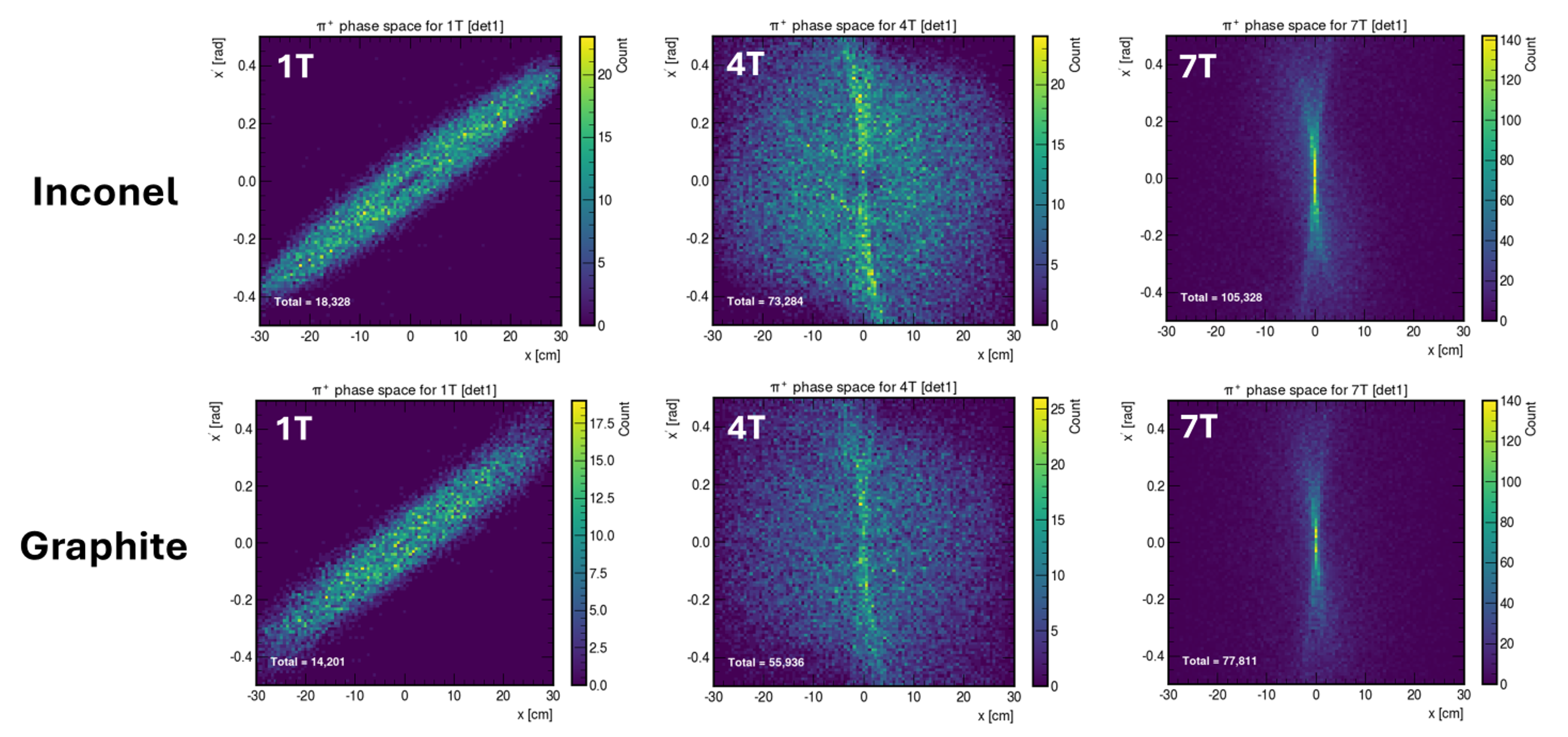}
    \caption{Transverse phase-space of $\pi^+$ at detector 1 (at the end of the solenoid) for Inconel (top) and graphite (bottom) targets at magnetic fields 1~T, 4~T, and 7~T (left to right), for pions with $190 < p_\pi < 360$~MeV/c. The total $\pi^+$ is given in each panel.}
    \label{fig:ruaa-phase-space}
\end{figure}

Fig.~\ref{fig:ruaa-phase-space} displays the phase space of the pions with momenta between 190 and 360~MeV/c, a range chosen to optimize the production of 200~MeV muons. The shape of the phase space changes as the field strength increases, and the total yield at detector 1 rises with field for both materials. At 1~T and 4~T, a low-density region appears at the center of the pion phase space. This effect is considerably more pronounced for Inconel than for graphite, and its cause has not yet been determined; it is the focus of ongoing work.

Taken together, the two figures show two clear trends. First, the Inconel target produces a higher pion yield than graphite at every field strength shown, consistent with its higher density. Second, increasing the field from 1~T to 7~T raises the $\pi^+$ yield at the first detector in the 190-360~MeV/c range and progressively focuses the phase space on the beam axis.

Two features were not anticipated: the dependence of the yield of pions escaping the target on the field strength and the low-density core in the low field strength phase-space distributions, which is stronger for Inconel. Understanding both is the immediate next step, since they affect which phase-space distribution reaches the next stage of the demonstrator. Future work will extend the analysis to muon yield and optimize the field topology against the acceptance of the downstream channel. Because the demonstrator deliberately uses a modest field to limit the cost and complexity of the front-end, the gain in yield from higher fields must be weighed against engineering cost, coil radiation load, and quench margin.

\section{Simulation of AGS Proton Bunch Compression for Muon Collider Applications}\label{sec:beckwith}
\byline{Rosalyn Beckwith}{Northeastern University}{Brookhaven National Laboratory}

\begin{figure*}[htbp]
  \centering
  \includegraphics[width=0.82\textwidth]{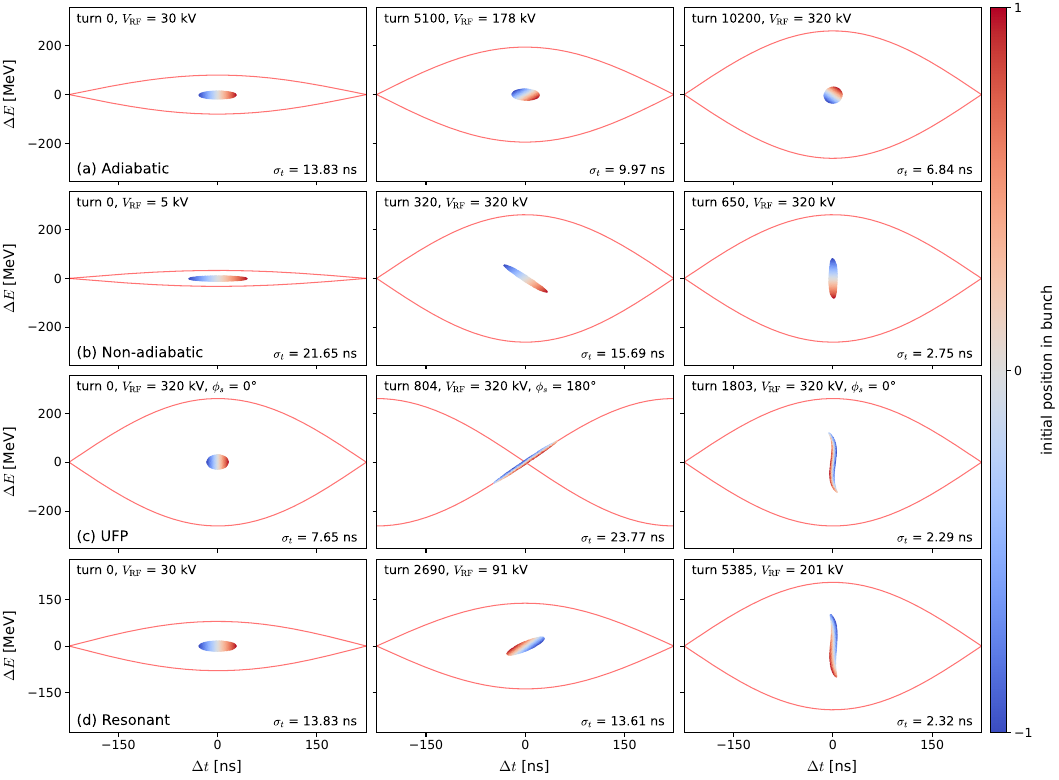}
  \caption{Simulated bunch evolution over one RF bucket for the four RF
  programs (baseline $J=1/2$ distribution, 1.35~eV\,s) are shown in rows (a) through (d):
  (a) adiabatic, linear ramp from 30 to 320~kV over 10\,000 turns;
  (b) non-adiabatic, jump from $V_\mathrm{start}=5$~kV to 320~kV over 5 turns;
  (c) UFP, $180^\circ$ phase jump at 320~kV with a 600-turn dwell;
  (d) resonant, modulation at $2f_s$ with depth $d=0.90$ from
  $V_\mathrm{start}=30$~kV. Columns show the initial bunch, an intermediate
  state, and the
  turn of minimum RMS bunch length ($\sigma_t$ in each panel). Color marks each
  particle's initial position; red curves are the separatrix.}
  \label{fig:beckwith-methods}
\end{figure*}

Muons for a muon collider are produced by striking a target with a
high-power proton beam, and their 2.2~$\mu$s lifetime requires fast capture,
phase rotation, and cooling. The proton bunch length sets the time spread of
the muon distribution entering the front end~\cite{Delahaye2019}, so the
driver needs short, intense bunches of about 2~ns RMS. Brookhaven National
Laboratory's Alternating Gradient Synchrotron (AGS), a candidate driver for a
muon collider demonstrator, accelerates protons to 24~GeV with an $h=6$ RF
system, but its matched flattop bunches are 7--8~ns RMS. At fixed emittance a
shorter bunch carries a larger energy spread (Liouville's theorem), so
compression requires rotating the bunch in longitudinal phase space. 
This study uses simulations to assess whether the AGS can reach the 2~ns
target and which RF manipulation compresses the bunch most effectively. Fig.~\ref{fig:beckwith-methods} shows the RF programs compared.

\paragraph{Tracking code.}
A Python code follows macroparticles in $(\Delta t, \Delta E)$ relative to the
synchronous particle with a symplectic kick--drift map,
\begin{align}
\Delta E_{n+1} &= \Delta E_n + qV_n\left[\sin\!\left(\phi_s + h\omega_{\mathrm{rev}}\Delta t_n\right) - \sin\phi_s\right], \\
\Delta t_{n+1} &= \Delta t_n + \frac{\eta\,T_{\mathrm{rev}}}{\beta^2 E_s}\,\Delta E_{n+1},
\end{align}
where $\eta=\gamma_t^{-2}-\gamma^{-2}$ is the slip factor and $V_n$ is the RF
voltage on turn $n$. All kinematics were derived from the AGS
parameters~\cite{Tanaka1996}: 24~GeV, 807.1~m circumference, $h=6$, momentum
compaction $0.0133$, and maximum RF voltage 320~kV, at flattop (above
transition) with $\phi_s=0$ (stationary bucket).

\paragraph{Baseline and scans.}
All methods shared a baseline of 1.35~eV\,s longitudinal emittance and a
uniformly filled elliptical ($J=1/2$) distribution. For each method the main
control parameter was scanned, recording the minimum RMS bunch length and the
turn at which it occurred.

\paragraph{Adiabatic ramp.}
The voltage is raised slowly compared with the synchrotron period, so the bunch
stays matched and the emittance is preserved (Fig.~\ref{fig:beckwith-methods}a).
This verifies the code and sets the adiabatic limit.

\paragraph{Non-adiabatic bunching.}
The voltage is jumped from a low $V_\mathrm{start}$ to 320~kV in a few turns
(Fig.~\ref{fig:beckwith-methods}b); the bunch, matched to the weak bucket, is
mismatched to the deeper one and rotates for a quarter synchrotron period.
Scanned: $V_\mathrm{start}$ and jump duration.

\paragraph{Unstable fixed-point (UFP) bunching.}
A $180^\circ$ phase jump places the bunch at the unstable fixed point, where it
shears along the separatrix (Fig.~\ref{fig:beckwith-methods}c); after a dwell,
the phase is restored and the bunch recaptured. Scanned: dwell time.

\paragraph{Resonant bunching.}Modulating the voltage at $2f_s$,  where $f_s$ is the synchrotron frequency,
parametrically drives the bunch quadrupole mode~\cite{Bai1999}, so compression
builds up over many periods (Fig.~\ref{fig:beckwith-methods}d). Scanned:
modulation depth $d$.

\begin{figure}[tb]
   \centering
   \includegraphics[width=0.6\columnwidth]{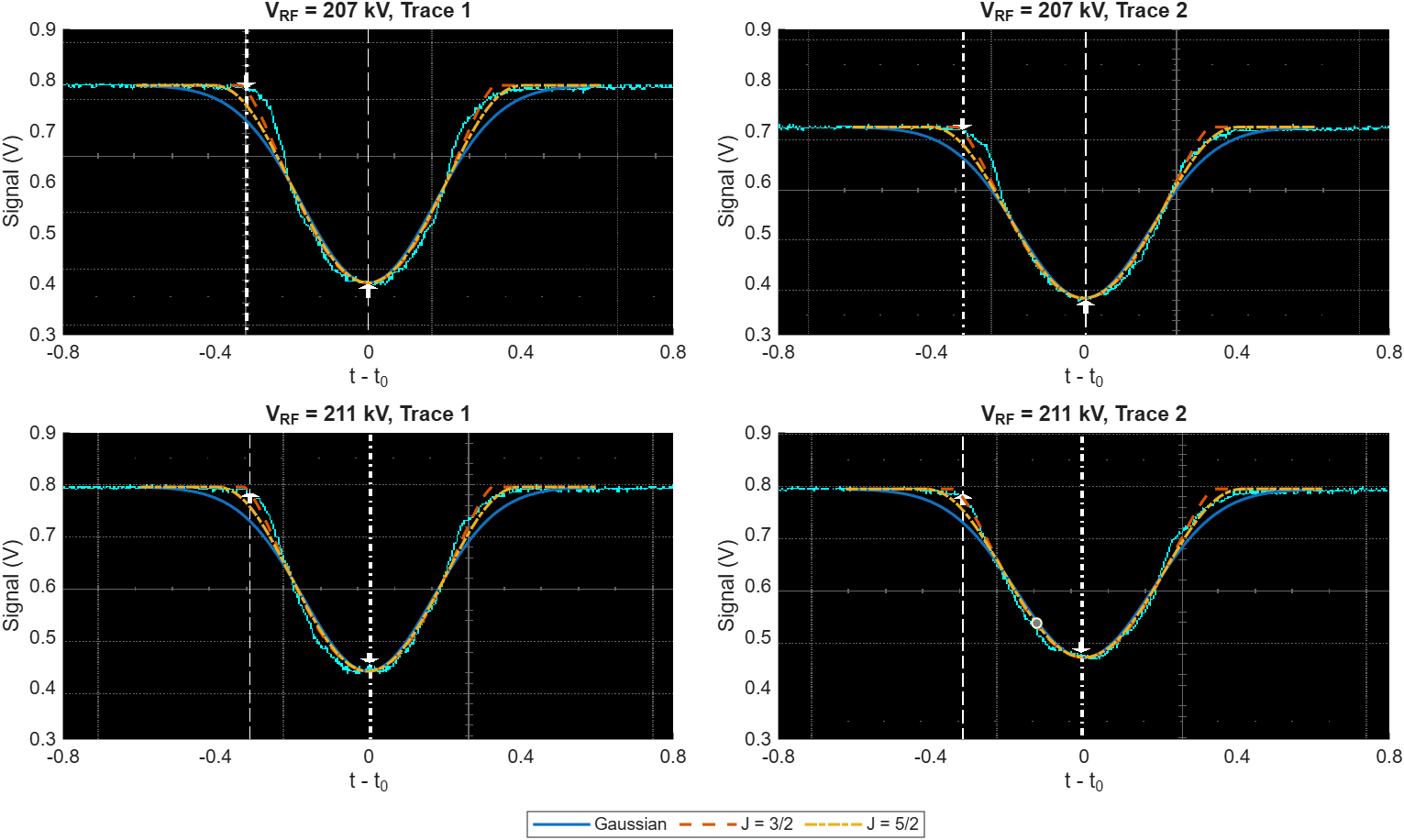}
   \caption{Digitized AGS wall-current-monitor bunch profiles at about 207
   and 211~kV (two traces each), compared with Gaussian, $J=3/2$, and $J=5/2$
   profiles with the same center, amplitude, and FWHM. Signals are
   baseline-subtracted and sign-inverted; $t_0$ is the FWHM midpoint.}
   \label{fig:beckwith-profiles}
 \end{figure}

\paragraph{Realism of the baseline.}
Concurrently, AGS wall-current-monitor traces at about 207 and 211~kV were digitized and
compared with a Gaussian and with profiles $[1-(u/T_J)^2]^J$ matched to the
measured center, amplitude, and FWHM (Fig.~\ref{fig:beckwith-profiles}).
The $J=3/2$ profile, the projection of a parabolic phase-space
density~\cite{Ng1998}, fit best on all four traces and was implemented as an alternative
initial distribution.

With the baseline distribution, no method met the 2~ns target. The UFP method gave the shortest bunch,
2.29~ns (600-turn dwell), followed by the resonant method at 2.32~ns
($d=0.90$) and the non-adiabatic jump at 2.75~ns ($V_\mathrm{start}=5$~kV,
5-turn jump). Rerunning the best
resonant case with the measured-profile $J=3/2$ distribution gave 1.84~ns,
below the target.

These results are comparative benchmarks under single-particle dynamics, not
yet predictions of machine performance. Next steps are to adopt the $J=3/2$
distribution and a revised emittance, add realistic RF constraints and
collective effects, re-optimize each method, and benchmark against established
longitudinal beam dynamics codes.

\section{Exploring a muon cooling section for a $\mu$-catalyzed-fusion-based Volumetric Neutron Source}\label{sec:chan}
\byline{Shek Hong Perseus Chan}{University of Hawai\kern0.05em`i at M\=anoa}{Oak Ridge National Laboratory}

Oak Ridge National Lab explores the feasibility of a Volumetric Neutron Source (VNS) based on $\mu$-catalyzed fusion. An up to 300~kW 1.3~GeV proton beam from the Spallation Neutron Source accelerator complex hits a target generating pions eventually decaying into muons. The resulting $\mu^-$ beam impacts on a deuterium--tritium mixture target causing fusion. The goal of this project is to initiate the design of a muon cooling channel and to evaluate its performance in terms of its potential impact on the VNS design and as a potential demonstrator of a Muon-Collider-relevant ionization cooling channel.

\begin{figure}[b]
   \centering
   \includegraphics[width=0.75\linewidth]{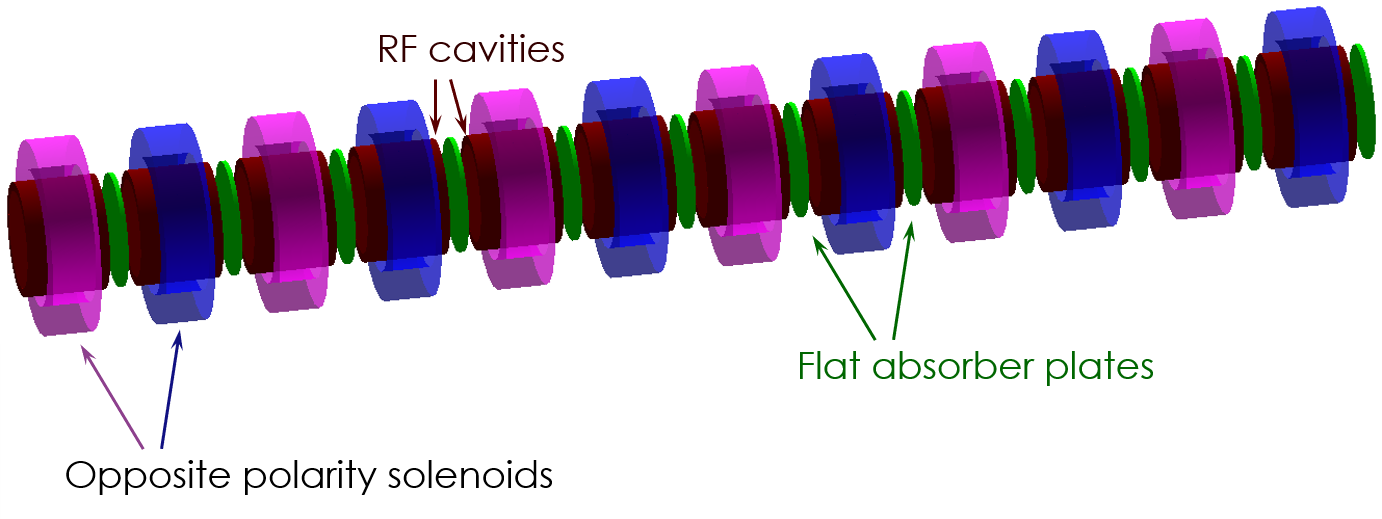}
   \caption{Muon cooling channel model.}
   \label{fig:hong_hfofo}
\end{figure}

Our starting point was a simplified version of an HFOFO channel shown in Fig.~\ref{fig:hong_hfofo}, where the solenoid pitch was removed, turning it into a straight channel more akin to the so-called rectilinear cooling design, to streamline its design and setup. The channel in Fig.~\ref{fig:hong_hfofo} consists of periodic cells with each cell including two RF cavities, two opposite-polarity solenoids and two flat absorber plates. 

\begin{figure}[t]
   \centering
   \includegraphics[width=0.75\linewidth]{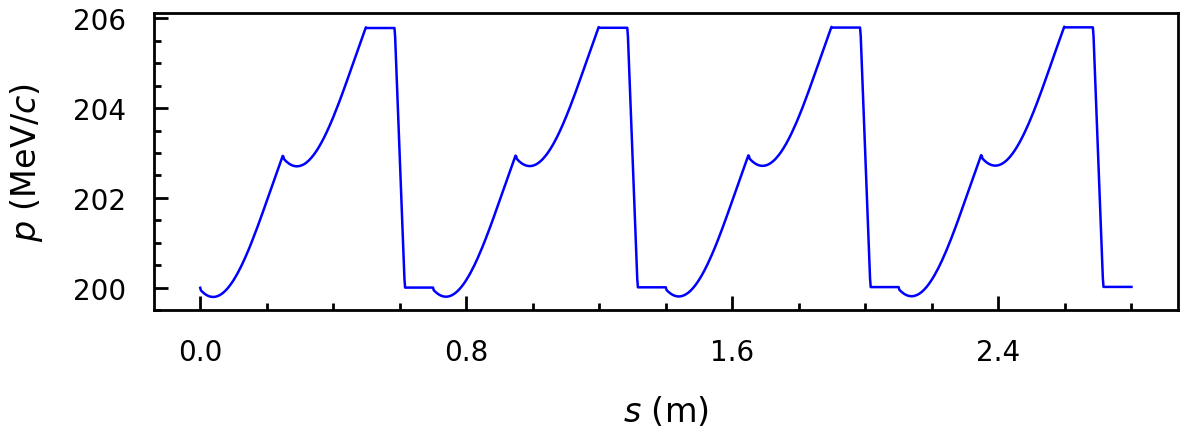}
   \caption{Reference momentum evolution along two periods of the cooling channel.}
   \label{fig:hong_p_vs_s}
\end{figure}

We optimized the RF cavity timing, so that each cell is periodic in momentum, i.e., the reference momentum is periodic with a period of the cell length as illustrated in Fig.~\ref{fig:hong_p_vs_s}. Note that, once the timing of the first cell is set up, the timing of all of the subsequent cells is defined by offsetting their cavity time delays by the appropriate number of the cell transition times.

\begin{figure}
   \centering
   \includegraphics[width=0.5\linewidth]{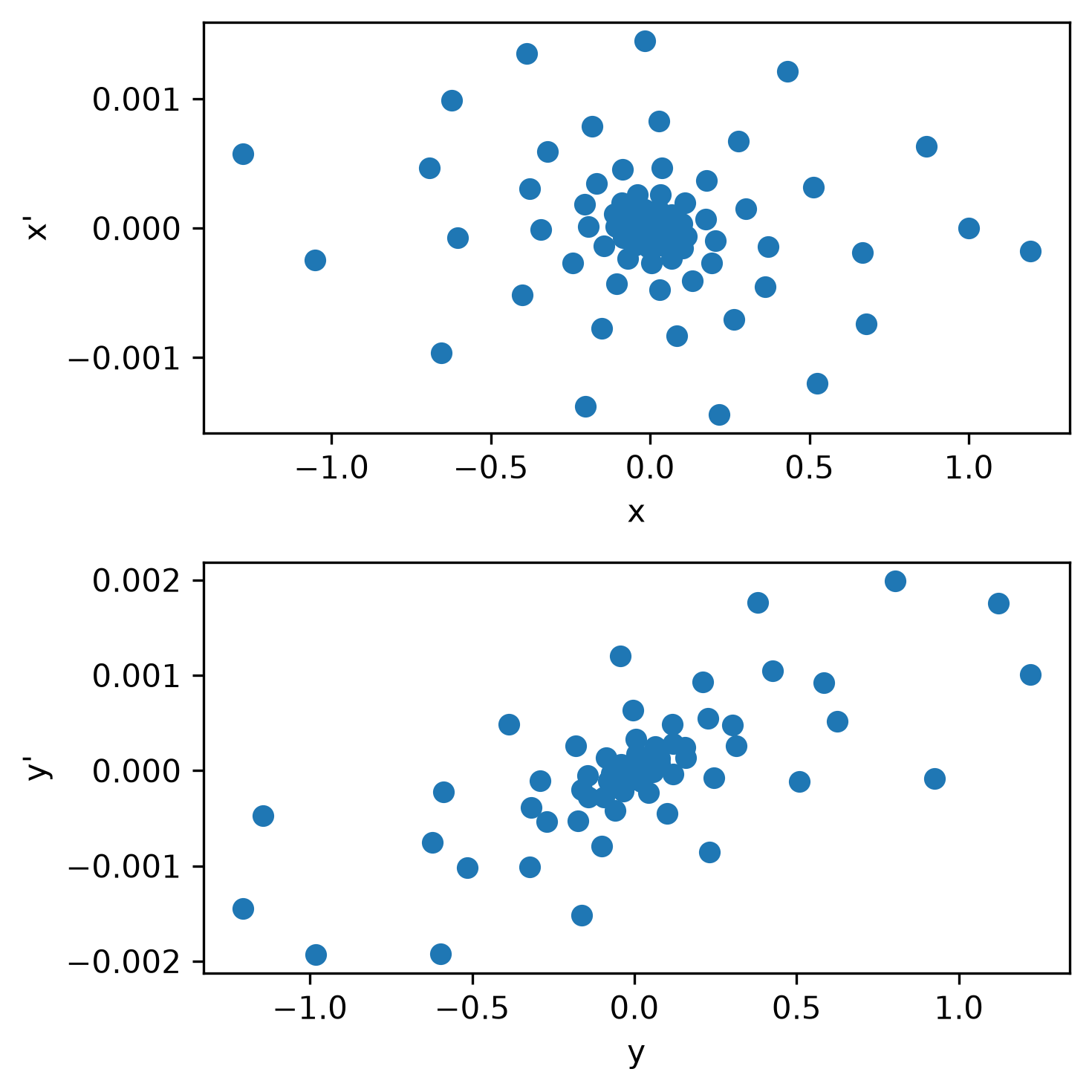}
   \caption{Horizontal (top) and vertical (bottom) phase-space trajectories of an initially offset particle in the cooling channel.}
   \label{fig:hong_phase_space}
\end{figure}

We verify the resulting channel setup by tracking a particle initially offset by 1~cm both horizontally and vertically. The particle is tracked through 100 cells of the channel with stochastic effects disabled. Figure~\ref{fig:hong_phase_space} illustrates the channel's cooling effect as the particle coordinates spiral inward from their initial values to zero from cell to cell along the length of the channel.  

We analyze the channel's linear optics by constructing a periodic linear coordinate transfer matrix. The matrix is extracted numerically by tracking six test particles with each particle initially offset by a small amount in one of the six corresponding dimensions. Because the transfer matrix is the Jacobian of the coordinate transformation over one period of the channel, its determinant gives an estimate of the relative reduction in the 6D phase-space volume of a matched beam over a single channel period. For our parameters, we found a fractional reduction of about 0.77 per period. 

The transfer matrix also provides information about the linear optics and allows for generating a matched beam distribution. We extract three complex-conjugate pairs of its eigenvalues. The normalized eigenvectors form a $6\times 6$ matrix $\overleftrightarrow{V}$. We then use it to calculate the $\Sigma$ matrix of a matched beam given three invariant emittances: 
\begin{equation}
    \Sigma = \overleftrightarrow{V} \tilde{\Sigma} \overleftrightarrow{V}^\dag,
\end{equation}
where $\tilde{\Sigma}$ is a $6\times 6$ diagonal matrix with the diagonal elements corresponding to the canonical emittances. Each of the three emittances occurs twice on the diagonal. Having the matched $\Sigma$ matrix allows for generating a multi-variate matched Gaussian distribution for further simulation studies.

\section{Modeling distributed power-coupling schemes of RF cavities for a muon collider}\label{sec:clark}
\byline{Olivia Clark}{University of Tennessee, Knoxville}{Lawrence Berkeley National Laboratory}

\begin{figure}[htbp]
    \centering
    \includegraphics[width=0.4\linewidth]{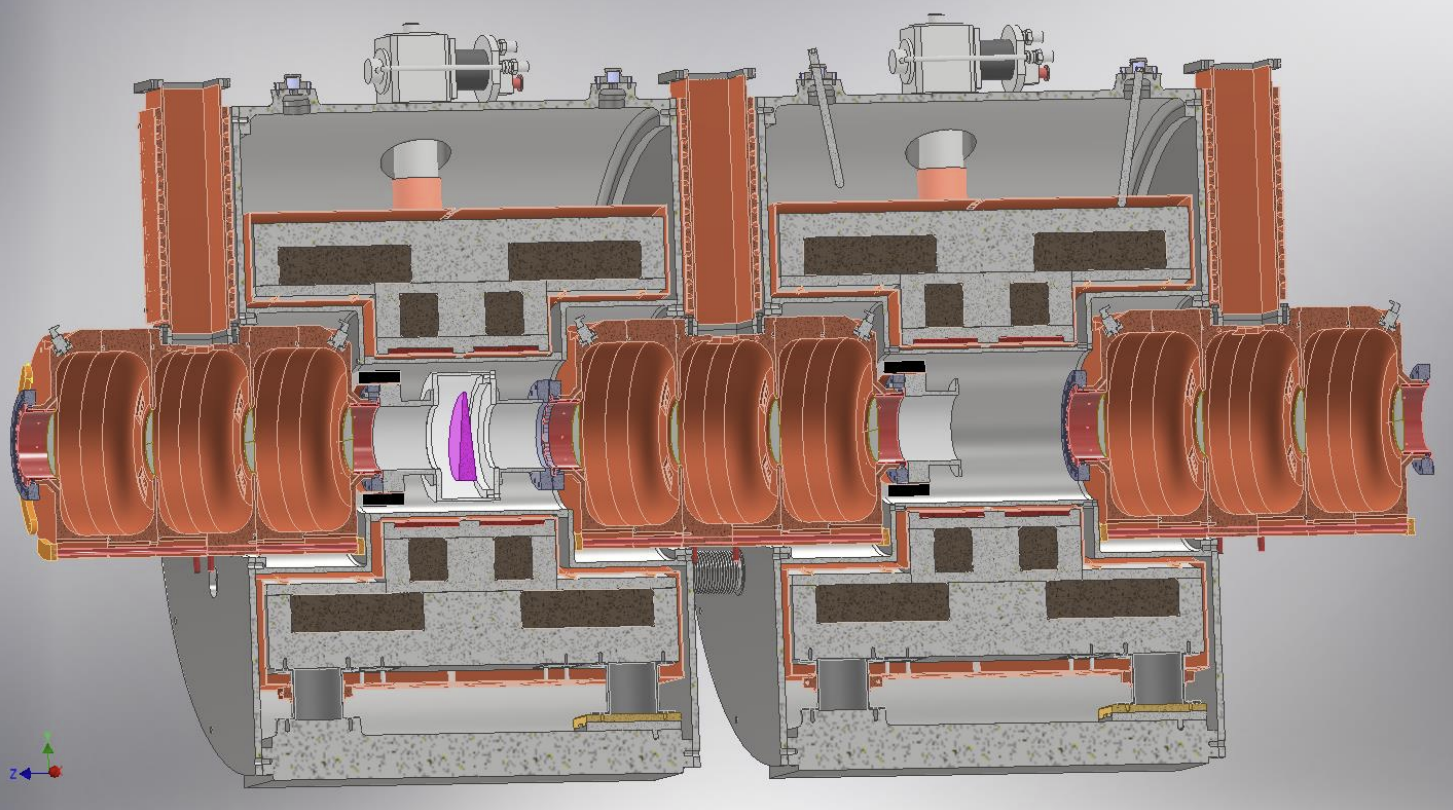}
    \caption{Schematic of a distributed powering scheme where three RF cavities are powered by a waveguide fit into the gaps between solenoids. \citep{statera:ipac2024-wepr38}}
    \label{fig:dist-coupling-example}
\end{figure}

The RF systems required for the ionization cooling portion of a muon collider are uniquely challenging to implement due to their placement within the tight bore of high magnetic field solenoids and the presence of absorbing material in the limited space between them. A distributed powering scheme is a compelling solution which proposes to use a single klystron to power multiple RF cavities through the use of a waveguide and couplers (Fig. \ref{fig:dist-coupling-example}) \citep{statera:ipac2024-wepr38}.
This work presents quantitative results of this scheme using CST's finite element analysis software as well as a discussion of its challenges and feasibility for the muon collider. 

The following figures of merit for the single resonant pillbox cavity are found by fixing the frequency to match the bunch frequency of the muon beam and optimizing the length of the pillbox for shunt impedance \citep{luo:ipac2024-tupr12}, \cite{gerigk2026rfbasicsi}.

\begin{figure}[htbp]
    \centering
    \includegraphics[width=0.5\linewidth]{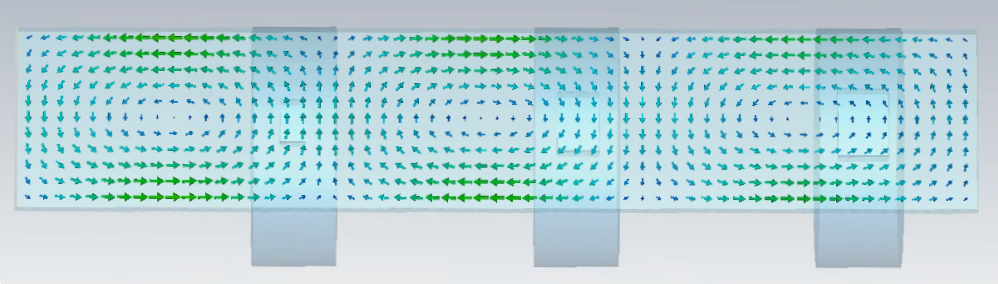}
    \caption{E-field patterns within a rectangular waveguide where three RF cavities are coupled. The fixed locations of these couplings give different field strengths within the cavities.}
    \label{fig:offset-fields}
\end{figure}

\begin{center}
\begin{tabular}{l r}
\hline

    Frequency (MHz) & 805\\
    Radius (mm) & 142\\
    Length (mm) & 100\\
    $RT^2/L$ & 4.85$\times 10^4$\\
    $Q_0$ & 2.51$\times 10^4$\\
    
\hline
\end{tabular}
\end{center}
The key challenge in extending the concept of the single cavity system to a many-cavity, distributed one is in ensuring equal gradients and phase between cavities. The necessary spacing between cavities is nominally set by the bunch frequency and speed of the incident beam as
\begin{equation}
    L = N \beta c / f_0.
\end{equation}
Non-distributed RF cavities share this spacing constraint, but have resonant fields that may be tuned independently of one another. In distributed structures, however, the waveguide acts to eliminate this degree of freedom. Instead, the gradients within cavities are dominated by the resonant mode within the waveguide that couples them with wavelength
\begin{equation}
    \lambda_z = \frac{c}{\sqrt{f_0^2 - f_c^2}},
\end{equation}
where $f_c$ is the cutoff frequency of the guide, dependent on its width. This constraint is shown in Fig. \ref{fig:offset-fields}, where now there is a discrepancy between the spacing between cavities fixed by the bunch frequency and the spacing between modes in the waveguide. 

To account for this, we relied on modification of the coupler geometry — implementing a widening or narrowing of the connection between the waveguide and cavity to achieve the appropriate amplification of field strength to correct for the discrepancy. With this approach, we were able to achieve approximately equal field strengths between cavities within $\pm 1\%$ of one another. However, this description is incomplete for a realistic implementation, and small differences of phase or field between cavities can lead to large changes in the phase-space RF ``bucket'' that determines the surviving muon population between RF cells. 

\begin{figure}[htbp]
    \centering
    \includegraphics[width=0.7 \linewidth]{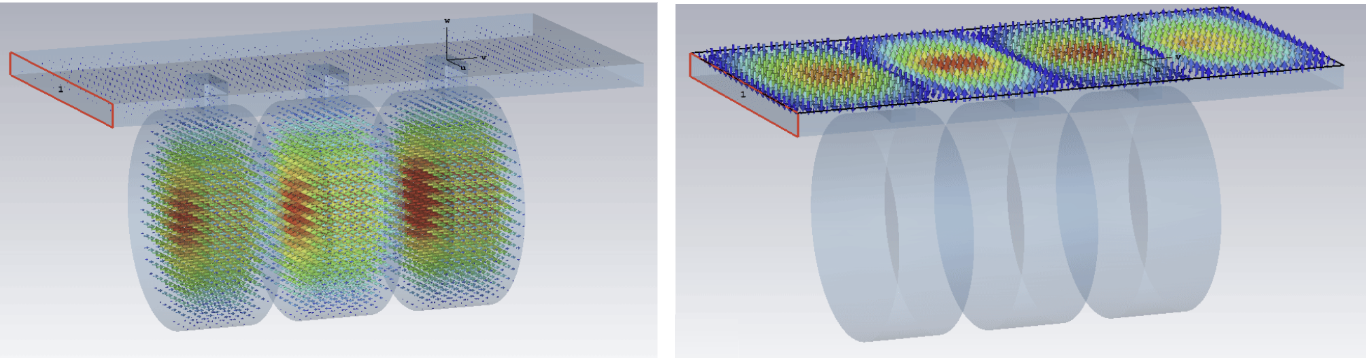}
    \caption{E-field gradient within cavities (left) and waveguide (right) for a coupled three-cavity structure.}
    \label{fig:tuned}
\end{figure}

\begin{figure}[htbp]
    \centering
    \includegraphics[width=0.45\linewidth]{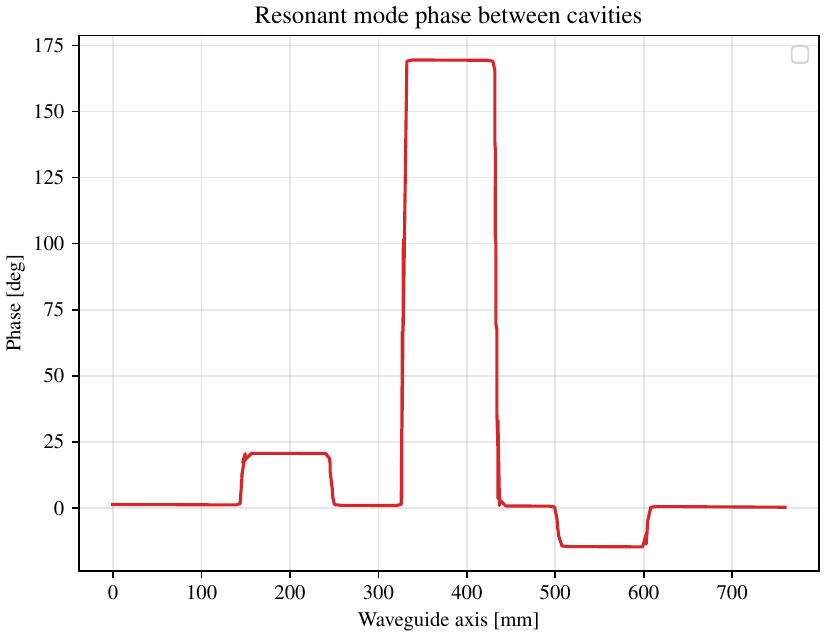}
    \includegraphics[width=0.45\linewidth]{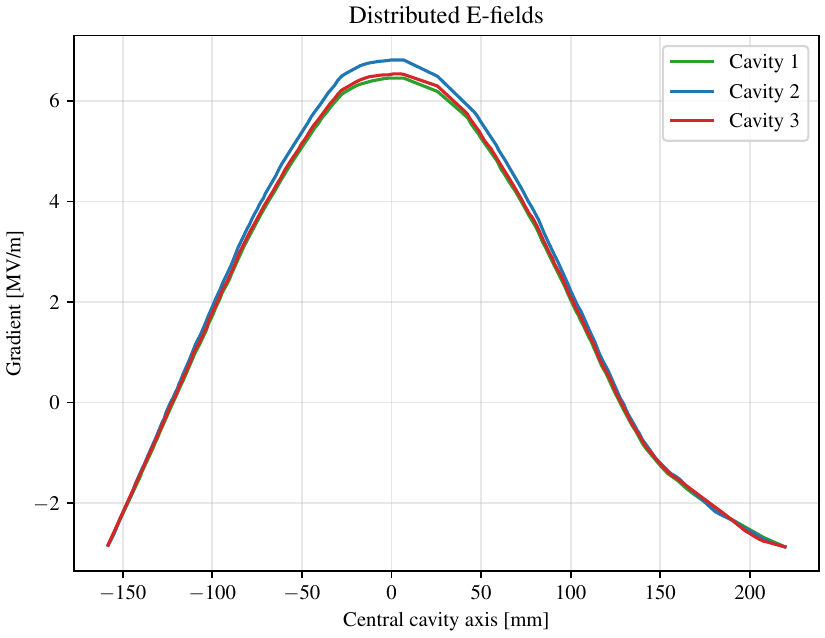}
    \caption{Phase offsets in degrees vs. Y position (left) and field strengths vs Z position (right) within cavities of the coupled cell.}
    \label{fig:field-and-phase}
\end{figure}

A feature of realistic distributed powering structures that has proved to be nontrivial is in the consideration of lossy backgrounds. When the RF structure is no longer considered to be made of a perfect electrical conductor, the presence of the powering port creates asymmetry in its boundary conditions, leading to the formation of a traveling wave within the guide. When there is an arbitrary phase offset between cavities due to this traveling wave, the total phase difference between subsequent cavities may be expressed as 
\begin{equation}
    \phi_1 - \phi_2 = \omega \frac{L}{\beta c} + \Delta \phi
\end{equation}
where $\Delta \phi$ is the offset imposed by the traveling wave. As always, the condition for the proper operation of RF is when this total difference allows for a particle bunch to be accelerated by an E-field of the same gradient and phase at each cavity location. Thus, the phase difference between cavities must equate to some $2 \pi N$. With the addition of the traveling wave this is made particularly challenging, as the number of resonant modes of the system scales exponentially with the number of coupled oscillators. In this case, independently modifying any portion of the cell — waveguide width, coupler geometry, cavity spacing, or cavity radius, for instance — is easily capable of tapping into a resonant mode that is unsuitable for the RF set to operate with the spacing provided originally by the bunch frequency. There is no analytical solution for the exact degree of this sensitivity, and typically the difference between mode frequencies is $\sim$0.01~MHz. Through very subtle variations of the spacing between cavities in combination with coupler geometry, however, equal field strengths can be obtained between lossy cavities (Fig. \ref{fig:tuned}, \ref{fig:field-and-phase}), though the phase offsets presented here are not at the exact $\pi$ mode required for acceleration. 

While more work needs to be done to correct for phase offsets, this work demonstrates that a tuning of RF cavity field and phase can indeed be accomplished via modifying coupler geometry and spacing between cells. Any implementation of this distributed scheme must take into account the mode sensitivity and ensure that the proper resonance can be maintained throughout the operation of each cell.

\section{AC-LGAD Study to Develop Minimally Destructive, Fast Silicon Instrumentation for a Muon Cooling Demonstrator}\label{sec:hanna}
\byline{Cici Hanna}{Princeton University}{Fermilab}

The measurement of the muon beam properties is an essential task for the success of a muon cooling demonstrator. A non-destructive measurement of the initial beam emittance must be compared to the final beam emittance and to simulations in order to validate cooling performance. Non-destructive instrumentation along the length of the beamline is also necessary for accelerator operation, including setting the phases of the RF cavities and tuning the beam for normal day-to-day fluctuations. A number of beam instrumentation techniques exist, but conventional techniques are designed for bunches of $10^9$--$10^{11}$ particles, and lack the precision required to characterize low-intensity ($10^4-10^6$) muon bunches in the demonstrator. A new instrumentation scheme is proposed, which would use AC-LGAD sensor technology to develop a minimally destructive beam velocity monitor for low-intensity semi-relativistic muon bunches. AC-LGADs (AC-coupled low-gain avalanche diodes) are thin, radiation-hard silicon detectors with small pixel size, high timing precision, and the ability to read out signals and recover quickly, necessary for a beam monitor in a 704 MHz demonstrator.

\begin{figure}[htbp]
    \centering
    \includegraphics[width=0.4\textwidth]{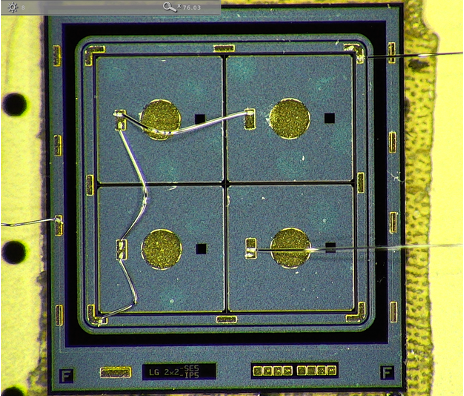}
    \hspace{2pt}
    \includegraphics[width=0.4\textwidth]{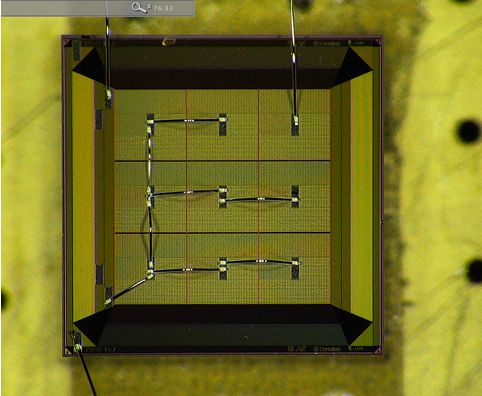}
    \caption{Different AC-LGADs evaluated at Fermilab, manufactured by Hamamatsu Photonics (left) and Tower Semiconductor (right).}
    \label{fig:lgad_pics}
\end{figure}

\begin{figure}[htbp]
\centering
     \begin{subfigure}[b]{\textwidth}
     \centering
         \includegraphics[width=0.40\linewidth]{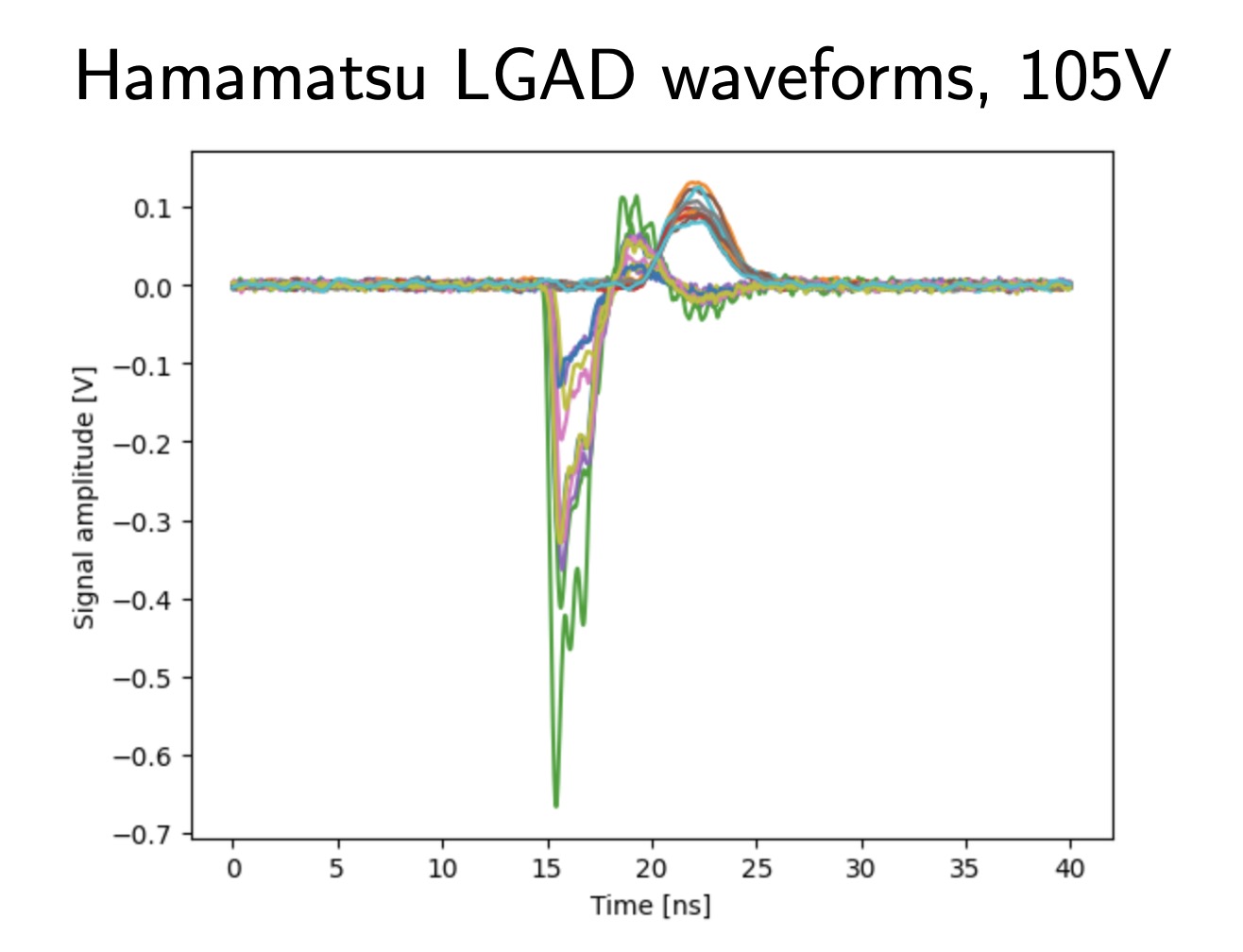}
         \includegraphics[width=0.40\linewidth]{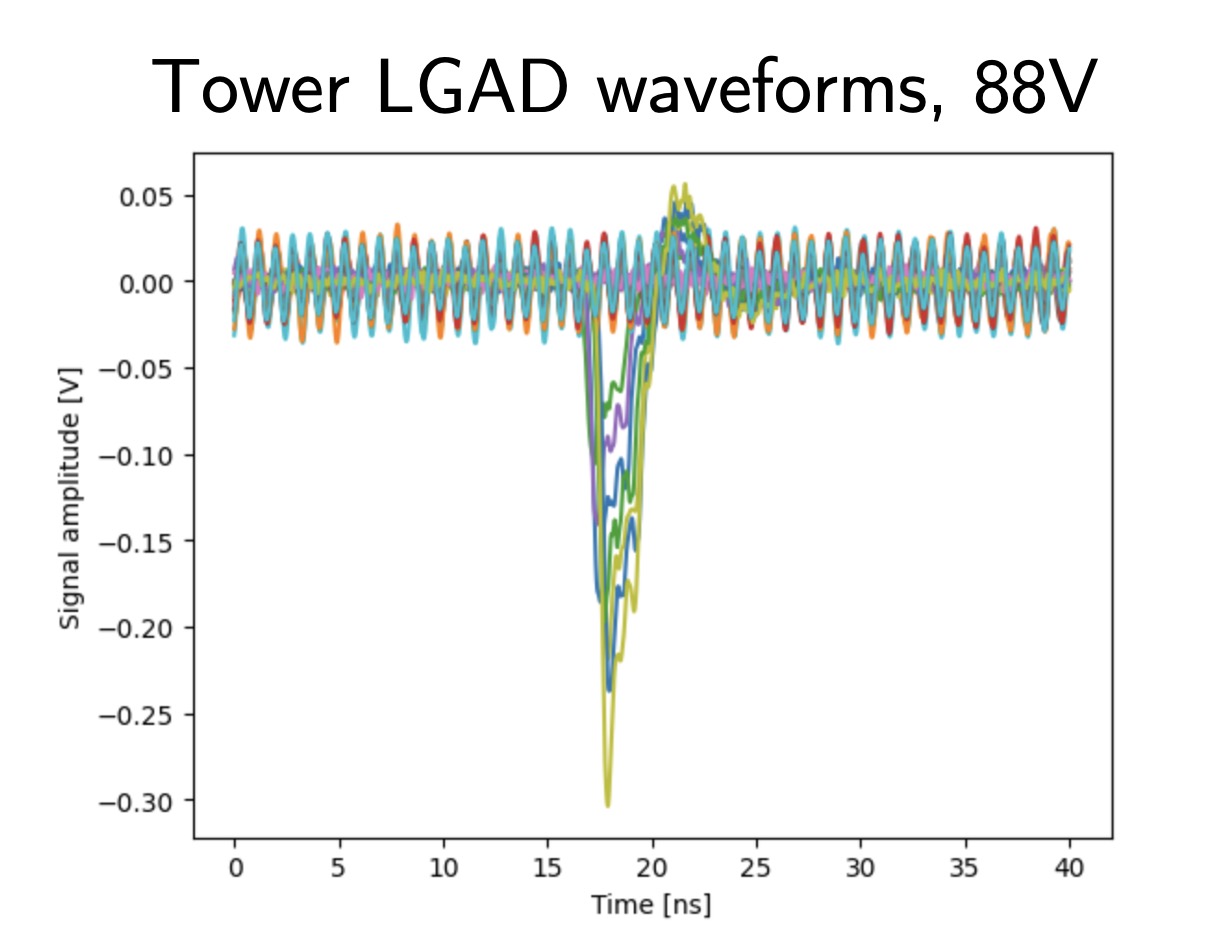}
        \caption{Waveforms of signal events on the different AC-LGADs. Note that the scales differ; the signal is more prominent with the Hamamatsu LGAD.}
     \end{subfigure}
        \vspace{2pt}
     \begin{subfigure}[b]{\textwidth}
     \centering
         \includegraphics[width=0.4\linewidth]{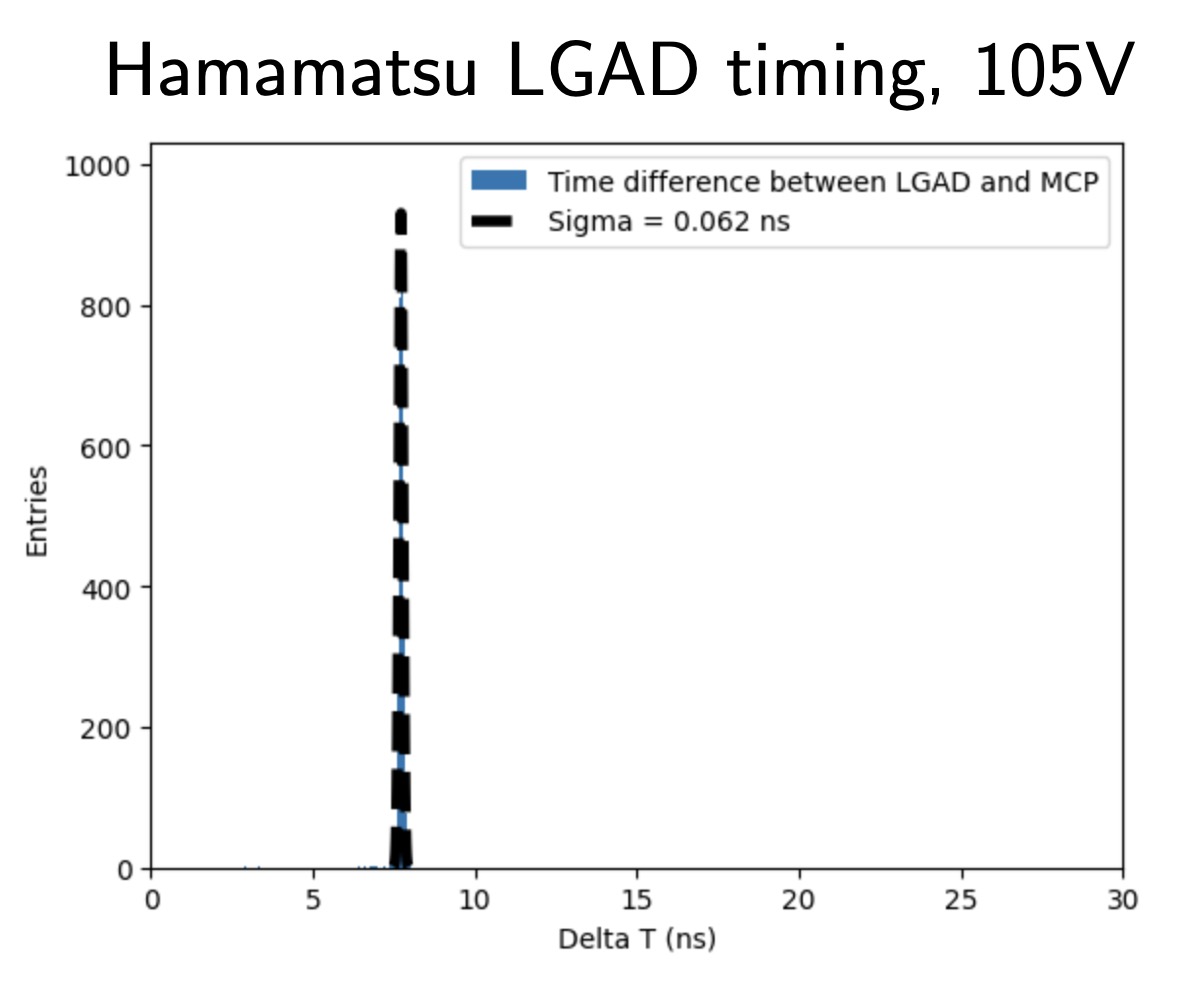}
         \includegraphics[width=0.4\linewidth]{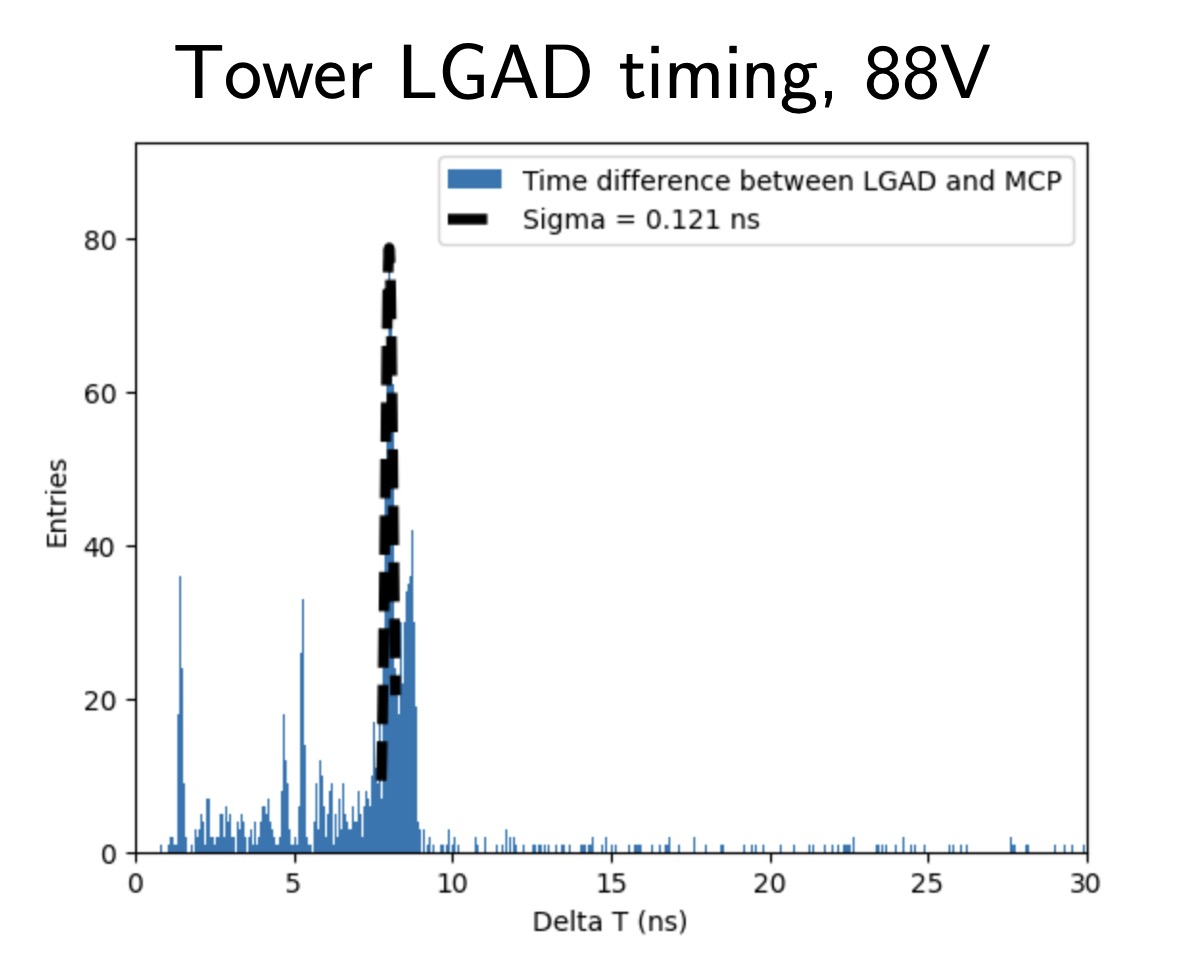}
         \caption{Timing precision of the different AC-LGADs. }

     \end{subfigure}
    \caption{Measurements performed to evaluate the performance of AC-LGADs manufactured by various techniques---more traditional AC-LGAD manufacturing by Hamamatsu, and an experimental CMOS technique by Tower Semiconductor.}
     \label{fig:lgad_figs}
\end{figure}

In order to gain familiarity with AC-LGAD characteristics and evaluation techniques, we participated in a number of measurements of AC-LGADs with the Fermilab Fast Timing group. Figure \ref{fig:lgad_pics} shows photos of two planes of AC-LGADs, manufactured in a traditional LGAD manufacturing method by Hamamatsu Photonics and manufactured with a more experimental CMOS technique by Tower Semiconductor. In order to evaluate the sensors, test signals from a small radioactive source are sent through both the LGAD and the MCP (microchannel plate). The MCP has an extremely precise timing response. Comparing the LGAD timing response to the MCP gives the timing precision of the LGAD. Figure \ref{fig:lgad_figs} shows measurements of waveforms on and the timing precision of both LGADs. Note that the scale of the plotted waveforms is different; the amplitude of the signals on the Hamamatsu LGADs is as high as double the signal of the Tower LGADs, and the Tower LGADs showed a persistent noise source that remained unidentified. The timing precision of the Hamamatsu LGAD is $\sim$60 picoseconds; the precision of the Tower LGAD is $\sim$120 picoseconds. The opportunity to gain familiarity with AC-LGAD operation and evaluation techniques was informative to ongoing efforts to prototype silicon-sensor-based beam instrumentation.

\section{Development of an S-band test station to be used for high magnetic field breakdown studies}\label{sec:morton}
\byline{Sophia Morton}{SLAC National Accelerator Laboratory}{SLAC National Accelerator Laboratory,\\
w/ Hannah Isaac (Wellesley College)}

A key component of the muon collider is the cooling channel, which sends the muon beam through absorbing materials and then reaccelerates with radiofrequency (RF) cavities to restore longitudinal momentum, reducing the overall beam emittance (area in phase space). A large challenge is the operation of the RF accelerating cavities near the high magnetic field of the focusing elements (primarily solenoids) that are present in the cooling channel to prevent the beam from dispersing. Rarely are accelerating cavities operated in strong magnetic fields at other beamlines, so there is little information about the stability of this operating configuration. 

The issue with operating RF cavities in a strong magnetic field is the focusing of particles present during a cavity breakdown \citep{palmerbreakdowninmagneticfield}. 
Breakdowns are a normal, unfortunately unavoidable part of operating an RF cavity, and occur when high electric fields in the cavity free electrons from the cavity surface, creating a plasma. These electrons are thought to originate from small imperfections on the cavity walls, which act as field emitters. The electrons emitted splatter onto opposite walls and can lead to damage. Without a magnetic field present, these electrons are not focused, so the cavity does not receive all the damage in a concentrated spot. This effect is mitigated by conditioning the cavity by slowly increasing the field strength and smoothing the cavity surface by inducing small breakdowns. 

\begin{figure}[tb]
    \centering
    \includegraphics[width=0.75\linewidth]{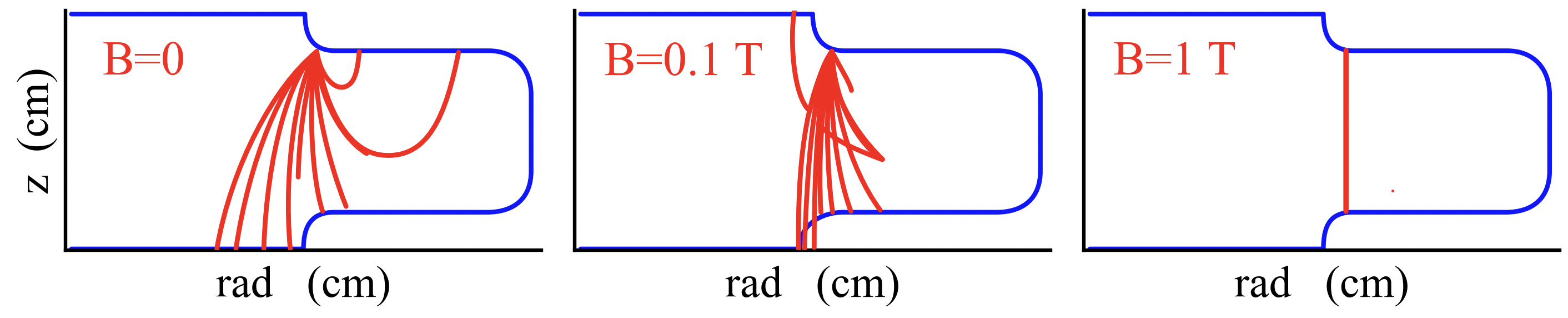}
    \caption{Breakdown in a strong magnetic field, adapted from \citet{palmerbreakdowninmagneticfield}. Rather than being distributed, the induced electrons are focused when an external magnetic field is present, causing a large amount of damage in one specific spot. }
    \label{fig:beamlet}
\end{figure}

Breakdown in a strong magnetic field is in a different operational regime, in which single breakdown events may significantly damage the cavity. Instead of the emitted electrons spraying onto opposing walls, the particles can get focused from their emission point onto a small area elsewhere on the cavity surface (Fig. \ref{fig:beamlet}). This concentrated beam can burn the cavity surface. This degrades the quality factor of the cavity and detunes the cavity by changing the cavity geometry. This is a problem for getting RF power back into the cavity to accelerate the muon beam. 

\begin{figure}[htbp]
\centering
 \begin{minipage}[t]{0.48\textwidth}
        \centering
        \includegraphics[width=0.75\linewidth]{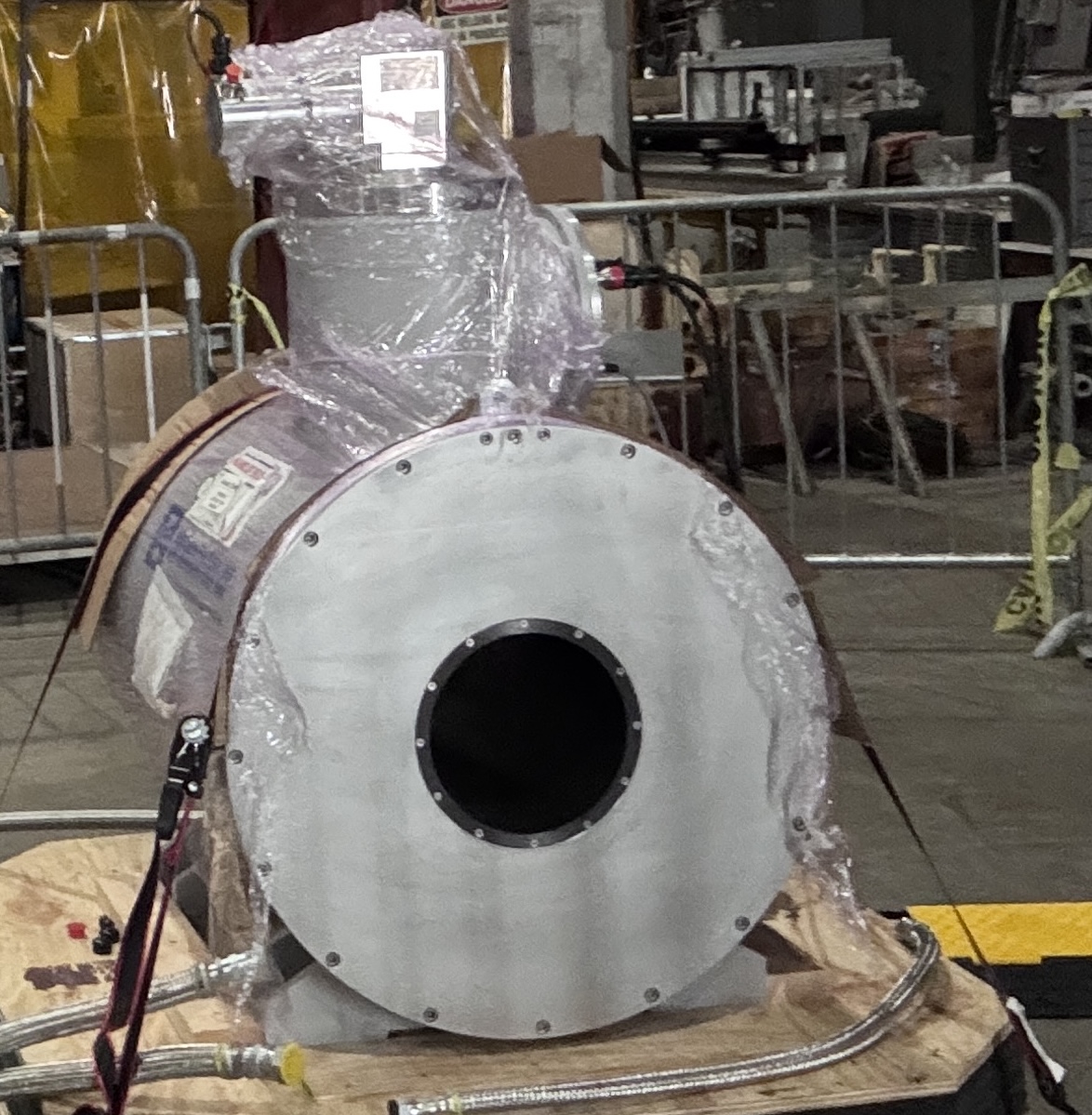}
        \caption{The 5 Tesla solenoid with a 9.5-inch diameter bore in End Station A at SLAC, where its performance will be verified before installation in the NLCTA bunker.}
        \label{fig:solenoid}
    \end{minipage}
\hfill
\begin{minipage}[t]{.48\textwidth}
  \centering
  \includegraphics[width=\linewidth]{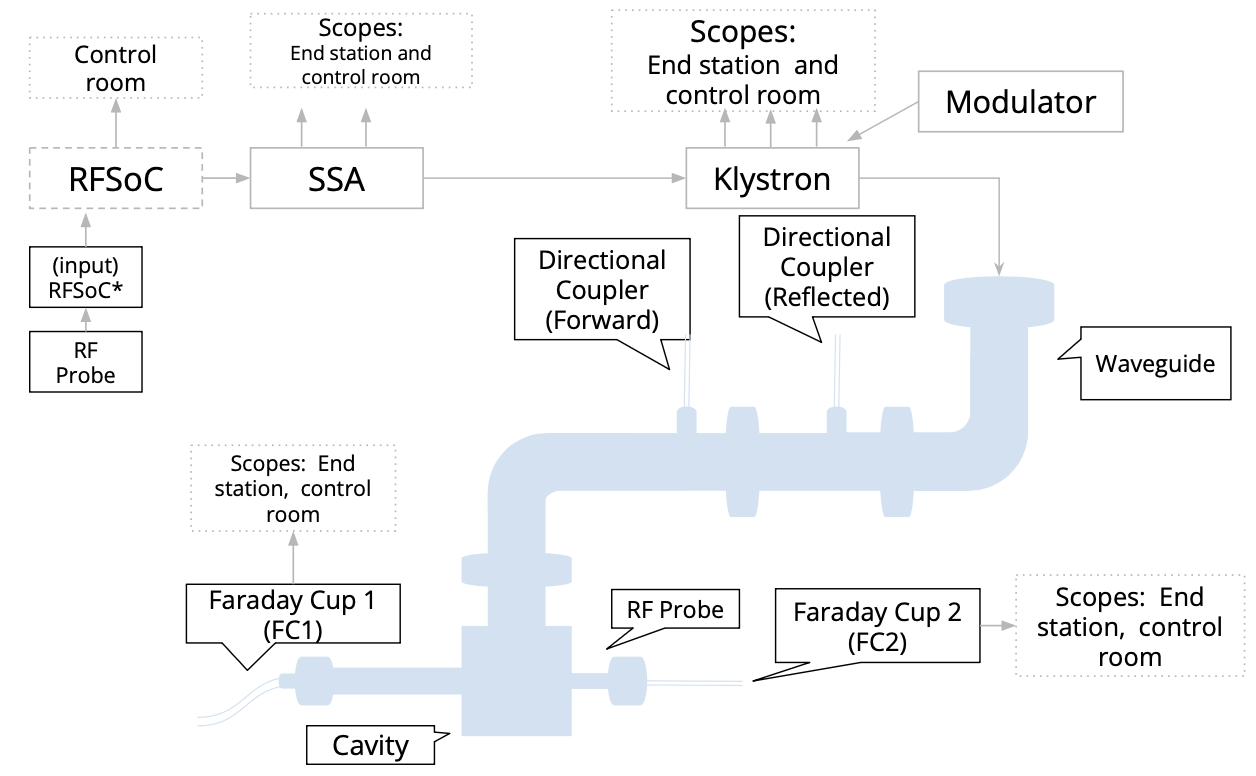}
  \caption{The RF layout for the S-band test area. The RF probe on the cavity is read by the RFSoC. The LLRF from the RFSoC is amplified by the solid state amplifier (SSA) and klystron.}
  \label{fig:LLRFlayout}
\end{minipage}
\end{figure}

\begin{figure}[htbp]
    \centering
\begin{minipage}[t]{.48\textwidth}
  \centering
  \includegraphics[width=\linewidth]{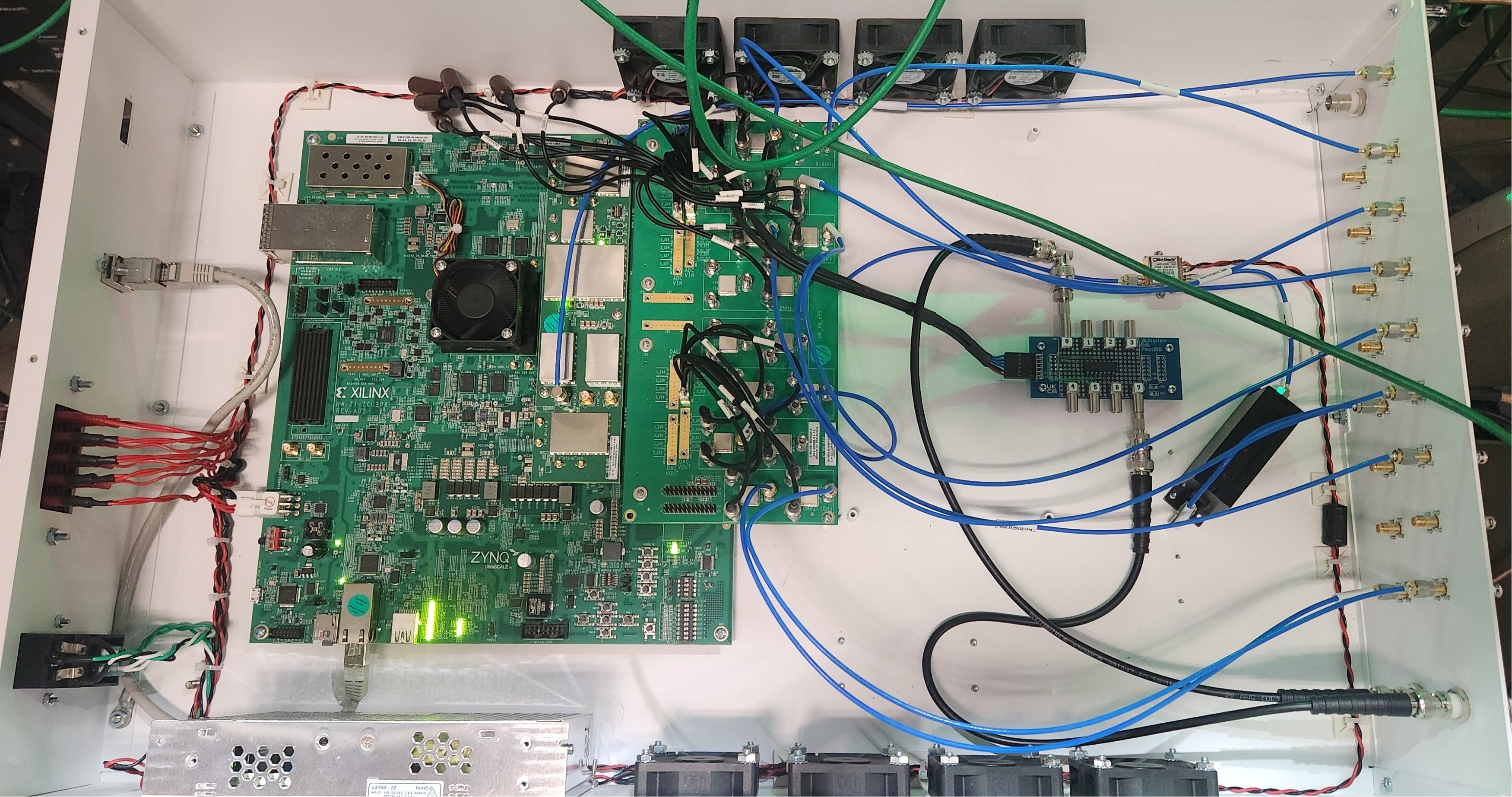}
  \caption{The RF System on a Chip board inside its housing chassis. On the right are the RF input and output ports, which can be configured for up to 8 inputs and outputs. The board can also input and output a trigger signal (bottom right black cables) for synchronization with the rest of the RF systems.}
  \label{fig:rfsoc}
\end{minipage}%
\hfill
    \begin{minipage}[t]{0.48\textwidth}
        \centering
        \includegraphics[width=\linewidth]{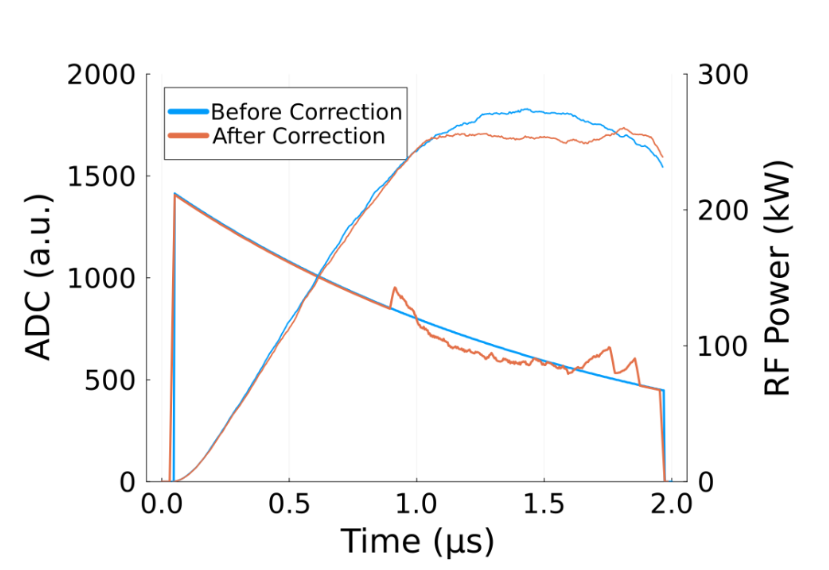}
        \caption{An example of pulse shaping with the RFSoC. The input RF
        signal (lower pulse) is adjusted to correct the pulse in the cavity
        (upper pulse). The output LLRF signal is read out in arbitrary units.}
        \label{fig:rfsocpulseshaping}
    \end{minipage}
   
\end{figure}

This motivated the study of RF cavity operation in a strong magnetic field, which will be tested at the Next Linear Collider Test Area (NLCTA) at SLAC National Accelerator Laboratory with a single S-band (2.856 GHz) cavity and a 5 T solenoid. At its current status, the 5 T solenoid (Fig. \ref{fig:solenoid}) has been procured and will be quality tested by the end of 2026. The S-band cavity is connected to an S-band klystron which amplifies an RF signal originating from a low-level RF system called the RFSoC \citep{liu2026highpowertestintegrationdirect} (RF System on a Chip, Fig. \ref{fig:rfsoc}) as shown in Fig. \ref{fig:LLRFlayout}. 

The RFSoC is a next-generation low-level RF (LLRF) board that integrates direct RF sampling for data collection with local processing and algorithmic control with an FPGA for high-precision RF outputs (Fig. \ref{fig:rfsoc}). The ability to directly sample RF inputs allows for local control of real-time frequency tuning and pulse shaping feedback of the RF output pulse.

Because the RFSoC can input and output RF signals, active feedback loops are easy to implement. Both frequency tuning (to stay on the cavity resonance) and pulse shaping (to create a flat pulse in the cavity) are able to be performed. The frequency tuning is done using the drift in RF phase out of the cavity relative to a reference frequency in the RFSoC. 

In the pulse shaping feedback the RFSoC reads the signal in the cavity from an RF probe and accordingly adjusts its low level RF output pulse to create a flat top pulse in the cavity (Fig. \ref{fig:rfsocpulseshaping}). Creating a flat RF pulse in the cavity is useful for relating the RF power in the cavity to the breakdown rate. Without a flat pulse it is hard to say what the field strength was at the time of breakdown. Additionally, it helps to maintain a high electric field in the cavity, which creates the ideal environment for breakdown studies since the high field is needed to induce breakdown events. 

Another helpful feature of the RFSoC is its ability to do automatic conditioning and breakdown statistics, an otherwise lengthy and tedious process. By reading in Faraday cup signals on a scope to detect breakdown events (large, short voltage pulses on a scope), the system can use the breakdown rate to decide when to slowly step up in power while also automatically tuning to keep the cavity on resonance and shaping the pulse to maintain the constant power level. 

The current status is that a graphical user interface has been created for controlling the RFSoC: implementing tuning, pulse shaping, RF readout, and automatic conditioning and breakdown statistics. High magnetic field breakdown studies will be performed once the 5 T solenoid has been quality tested and installed into the NLCTA bunker. 

\section{Horn and Co-axial Pion Focusing for a Muon Cooling Demonstrator}\label{sec:rao}
\byline{Prateek Rao}{University of Wisconsin--Madison}{Fermilab}

A muon cooling demonstrator requires a compact front end that captures a useful fraction of the pions produced at the target and delivers a beam that can be matched into the downstream channel. High-field solenoidal capture provides broad angular acceptance, but its large shielded bore, superconducting magnet, cryogenics, and radiation environment motivate the study of a simpler pulsed-conductor alternative. This project developed magnetic-horn and straight co-axial focusing structures, with the initial design models optimized to deliver positive pions through the Fermilab AP0 downstream window.

\begin{figure}[!ht]
  \centering
  \includegraphics[width=0.37\linewidth]{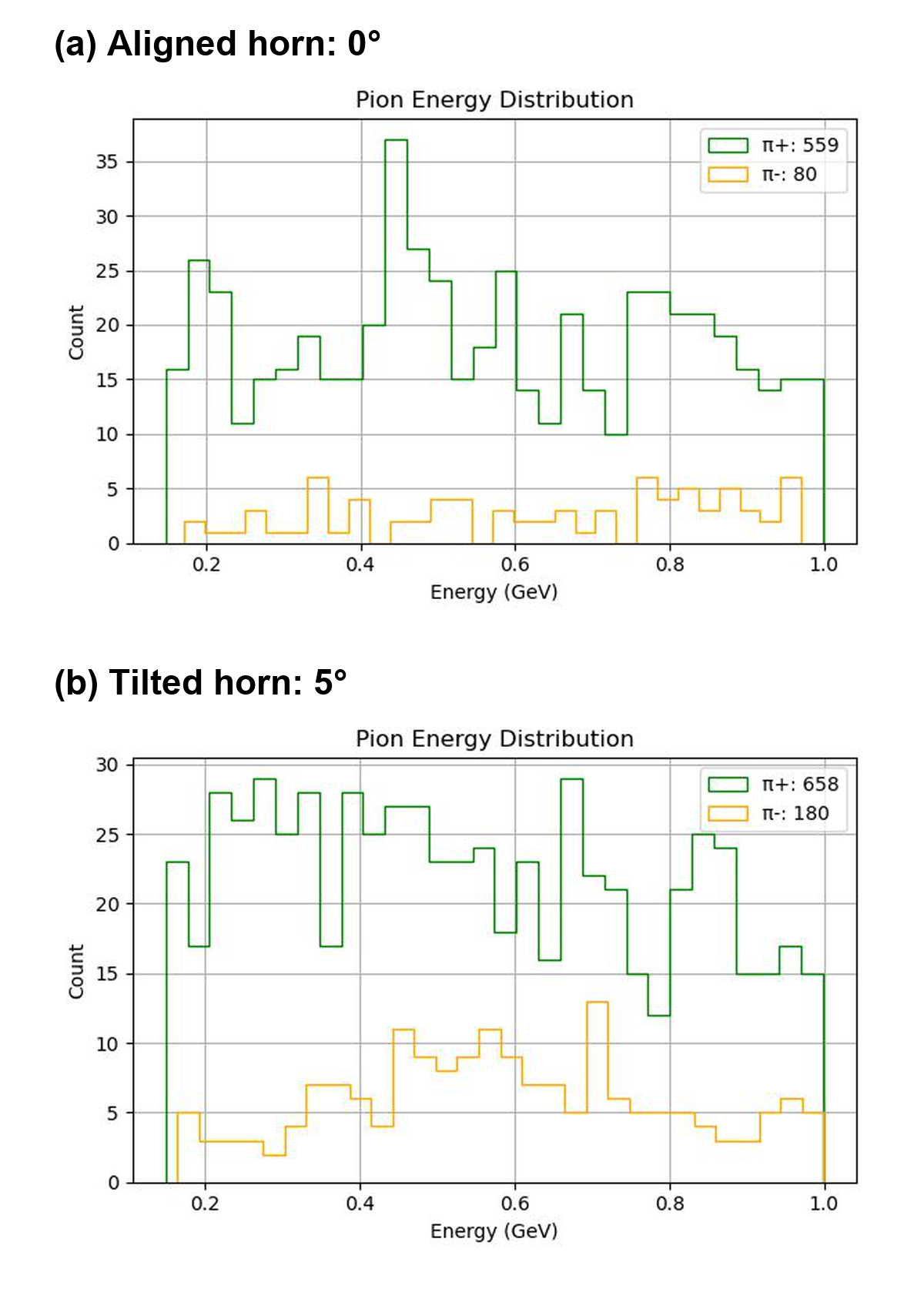}
\includegraphics[width=0.45\linewidth]{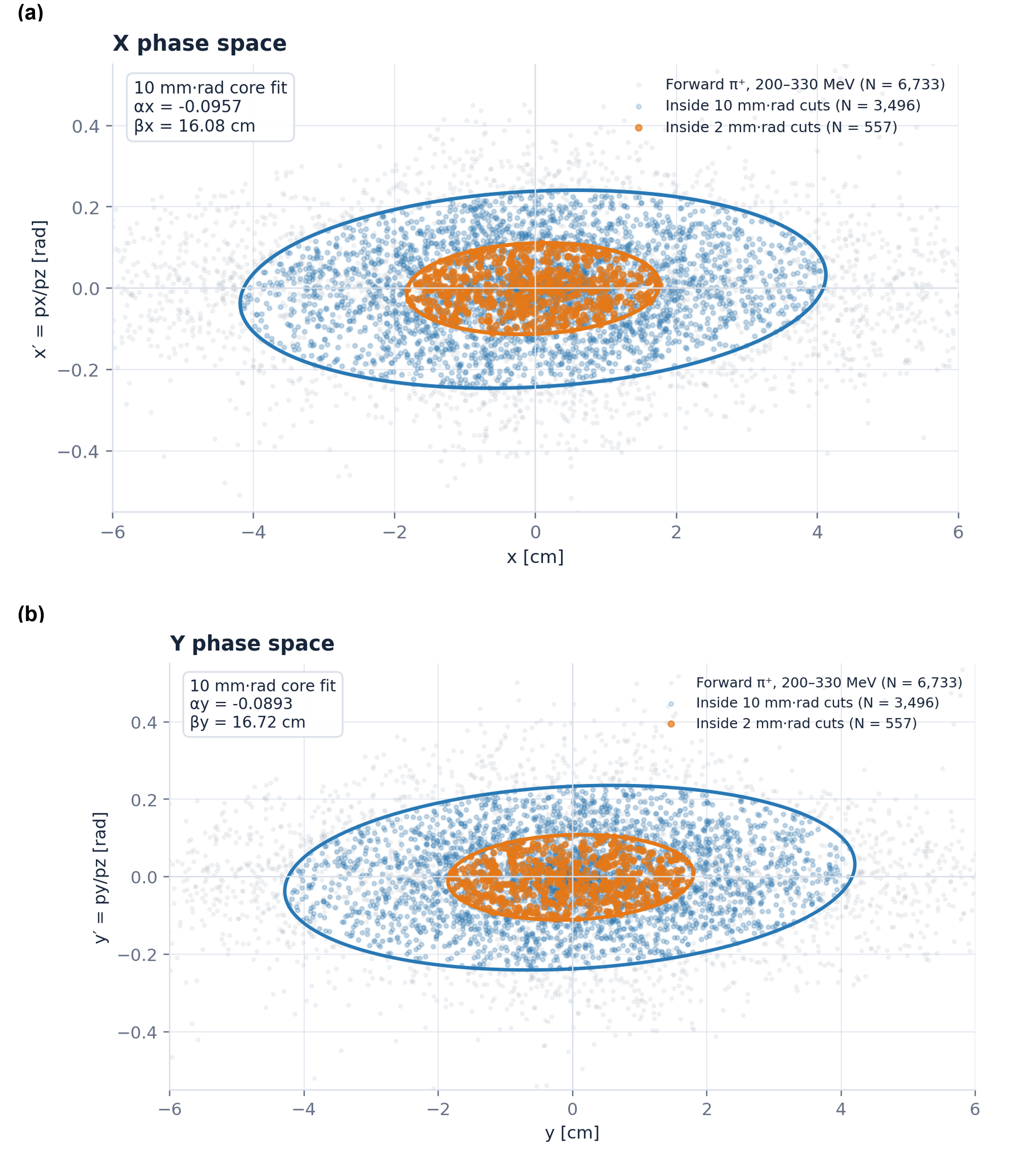}

  \caption{(Left) Pion-energy distributions in the aligned (0$^\circ$) and tilted (5$^\circ$) horn studies. The two original histograms are shown at a readable size; their plotted counts alone do not measure transmission through the downstream AP0 window. (Right) Independent 100,000-primary co-ax validation at the exit: (a) horizontal and (b) vertical pion phase space. Gray points are the 6,733 forward $\pi^+$ in the 200--330~MeV kinetic-energy band, blue points survive the intersected 10~mm\,rad cuts (3,496), and orange points survive the refitted intersected 2~mm\,rad cuts (557). The insets give the refitted-core Twiss $\alpha$ and $\beta$ in each plane.}
  \label{fig:rao-study-progression}
\end{figure}

The initial work used an analytical horn model, FLUKA particle production~\cite{fluka1}, and Bayesian optimization to shape an inner conductor around representative pion trajectories~\cite{rao2026horn}. The optimization objective was transmission through the AP0 window rather than yield immediately at the horn exit. The model therefore included the restricted window approximately 2.2~m downstream and the roughly $3^{\circ}$ AP0 beamline geometry. Circular and elliptical conductor profiles, horn tilt, target offsets, and separate dipole steering were then evaluated against this same AP0 acceptance. Ellipticity produced little improvement in the selected sample. Tilting the capture structure increased losses at the window, and an apparent offset-induced steering effect disappeared after a conductor-thickness error in the field model was corrected. These results motivated separating capture from steering and studying a straight co-axial section as a capture element. Figure~\ref{fig:rao-study-progression} compares the aligned and 5$^\circ$-tilted horn cases at a readable scale; the other geometry studies are described in the text.

The co-ax consists of a cylindrical inner conductor and a concentric outer return conductor. The current produces the toroidal field
\begin{equation}
  B_{\phi}(r)=\frac{\mu_0 I}{2\pi r}, \qquad r_i<r<r_o,
\end{equation}
which gives an inward radial force on forward-moving positive particles in the annular gap. A Geant4 model~\cite{geant4} was used to optimize the current, inner-bore radius, outer-conductor inner radius, and active length. The reference study used a 90~cm graphite target of radius 0.6~cm and a 14~GeV proton beam. Two hundred optimizer trials were run with 10,000 primary protons each over 50--250~kA current, 1--5~cm bore radius, 10--45~cm outer radius, and 100--290~cm length.

For the later stand-alone co-ax optimization, particles were read 1~$\mu$m after the co-ax exit so that the capture element could be assessed independently before transport to the AP0 window. Each trial retained unique forward $\pi^+$ with 200--330~MeV kinetic energy. The transverse covariance was first fitted in both planes, the intersection of the 10~mm\,rad ellipses was used to remove outliers, and the covariance was refitted before applying intersected 2~mm\,rad ellipses. Designs were considered optically feasible when $|\alpha_x|$ and $|\alpha_y|$ were both below 0.1. The optimizer showed that feasible high-yield points clustered near 250~kA, small bore and outer radii, and active lengths near 110--130~cm. All four coordinates changed together, so these are correlations rather than controlled one-variable scans; boundary clustering does not establish an engineering optimum.

The selected design has a current of 250~kA, a 1.0~cm bore radius, a 10.7~cm outer-conductor inner radius, and a 113~cm active length. An independent 100,000-primary run produced 6,733 forward $\pi^+$ in the energy window. Of these, 3,496 survived the 10~mm\,rad filter and 557 survived the final 2~mm\,rad cut, corresponding to $5.57\times10^{-3}$ accepted pions per incident proton. The refitted core has $\alpha_x=-0.0957$, $\beta_x=16.08$~cm, $\alpha_y=-0.0893$, and $\beta_y=16.72$~cm. Figure~\ref{fig:rao-study-progression} shows the horizontal and vertical phase space, with the fitted Twiss parameters and accepted core enlarged for inspection.

For comparison, reprocessing the archived best tungsten/8~GeV co-ax exit sample with the same two-stage ellipse procedure gave 1,443 selected pions, 338 after the 10~mm\,rad filter, and 20 after the 2~mm\,rad cut. The graphite/14~GeV study therefore produced 27.9 times more final accepted particles in the reported best runs. This is not a material-only or beam-energy comparison: the target length, current, radii, co-ax length, and saved energy interval also changed. In addition, 557 is the count across the full exit scoring face, while 227 of those particles lie within the 1.0~cm central-bore radius. A final system comparison must therefore transport the particles through a common physical aperture and matching section.

The study demonstrates that the co-ax can produce a sizeable, nearly matched pion core in simulation and identifies the geometry that controls its performance. The next steps are a controlled target-material and beam-energy scan at fixed geometry, power and thermal checks for the 250~kA pulsed conductor, and a matched comparison with the reference solenoidal capture channel using a common downstream acceptance and timing window.

\section{Lattice Design of the Initial 6D Cooling Channel}\label{sec:riggall}
\byline{Caroline Riggall}{University of Tennessee, Knoxville}{Fermilab}
The nominal design for the muon collider accelerator complex calls for a pair of rectilinear cooling channels---one for each signed beam---for the 6D cooling stage. The rectilinear lattice achieves dispersion via dipole magnets placed at the absorbers, enforcing charge specificity---hence the duplicate channels. However, considering the large initial phase space of the beam post-pion decay, charge separation at this stage will result in significant losses. These losses have a multiplicative impact on the luminosity, and maintaining high transmission rates is essential to reaching target luminosities. Additionally, duplicate channels require increased construction costs. Alternative designs for the cooling complex leverage the Helical FOFO Snake (HFOFO), a charge-agnostic lattice built to serve as an initial 6D cooling stage before charge separation.

\begin{figure}[!htb]
   \centering
   \includegraphics*[width=0.8\columnwidth]{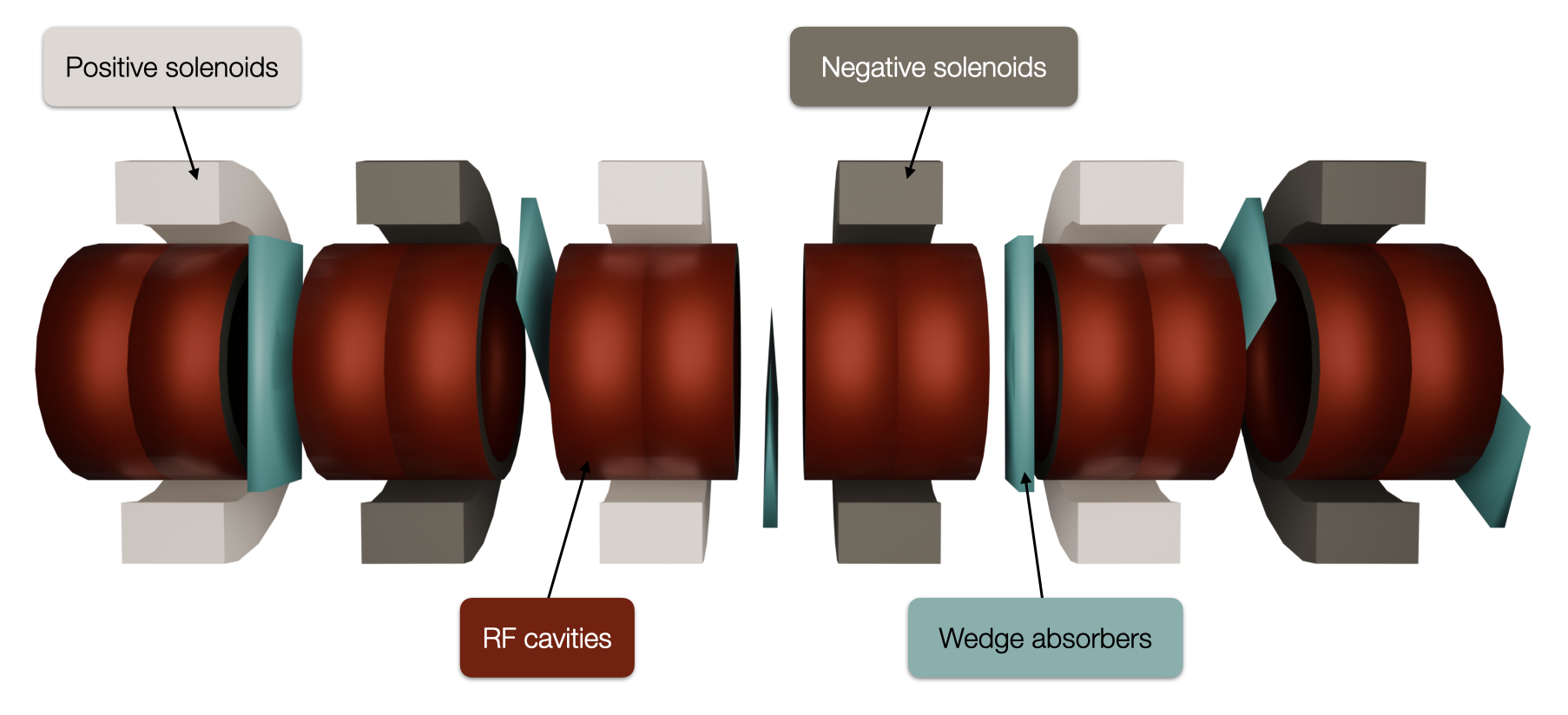}
   \caption{A model of one period of the HFOFO lattice in the $yz$-plane.}
   \label{fig:riggall1}
\end{figure}

The HFOFO lattice comprises alternating-polarity, inclined solenoids for focusing and dispersion generation, as well as RF cavities and LiH wedge absorbers. One period in the lattice is defined as six focusing elements and the subsequent gaps, as depicted in Figure \ref{fig:riggall1}. The construction is such that the minima of the beta function align with the absorbers to minimize emittance growth from multiple scattering and achieve a lower equilibrium emittance. Nominally, the initial cooling channel would comprise 30 periods, plus a section at the start for matching, making for a total length of 132 m. For a reference momentum of 221.8 MeV/c, as matched to the full channel ignoring stochastic effects, we would expect about 9\% beam loss due to decays over this length.

\begin{figure*}[!htb]
   \centering
   \includegraphics*[width=0.8\textwidth]{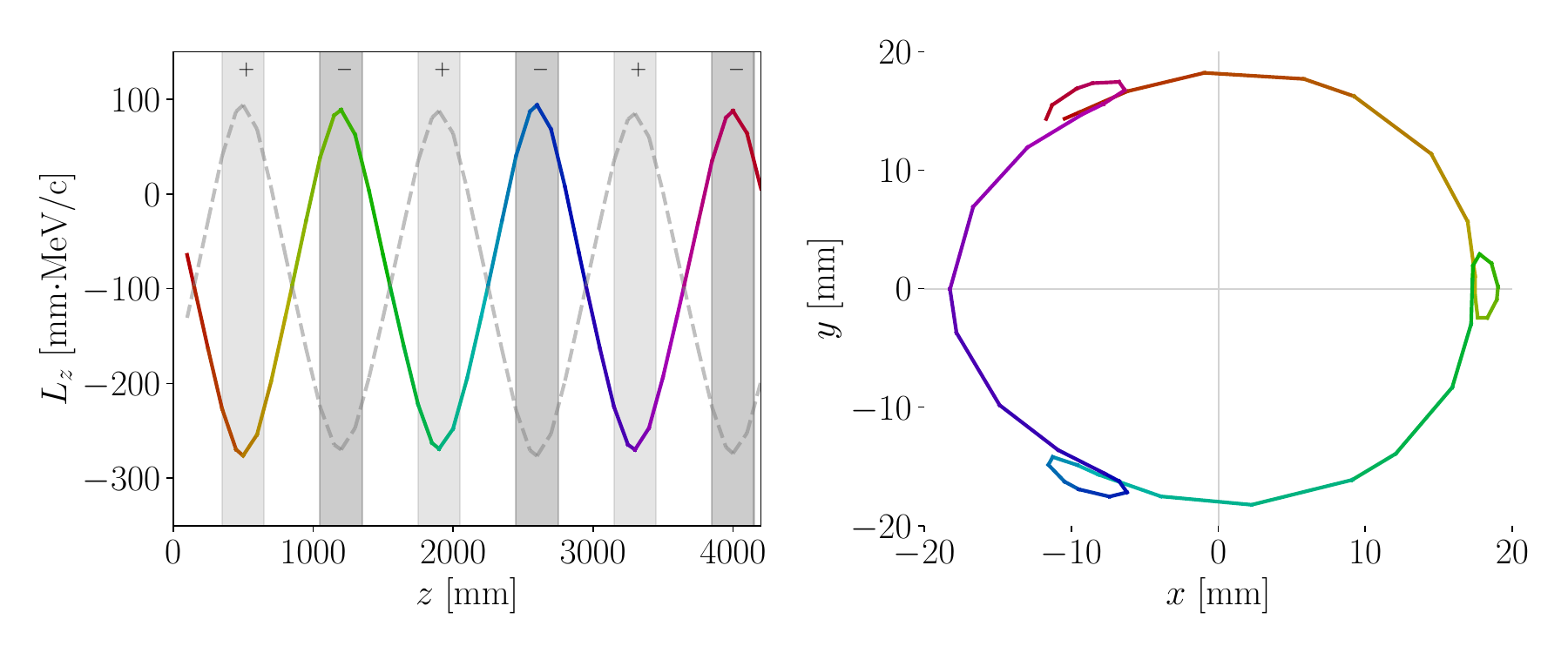}
   \caption{Orbit of a reference $\mu^+$ at 200 MeV/c.}
   \label{fig:riggall2}
\end{figure*}

Where HFOFO differs from standard ionization cooling channel designs is in the application of rotations about both the $x$- and $z$-axes. A constant $x$-rotation of 2.5 mrad is applied to each coil, inducing a dipole field and thereby dispersion. The successive $z$-rotations are periodic, advancing by 120$^{\circ}$ per solenoid. The effect of these second rotations is the generation of a rotating dipole field. Wedge absorbers are also arranged in groups of three angles, as seen in Figure \ref{fig:riggall1}, such that they are in phase with the solenoid rotations. Leveraging the alternating polarity of the FOFO lattice structure to have the first half of the period mirrored in the second half, this design yields identical, longitudinally offset orbits for $\mu^+$ and $\mu^-$---compatible with the bunch timing structure of the two beams exiting the front end. As shown in Figure \ref{fig:riggall2}, these orbits are dominated by Larmor motion, hence the lattice's (leading-order) namesake helical behavior.

HFOFO was pioneered by Yuri Alexahin during Fermilab’s Muon Accelerator Program, which ran from 2011 to 2016, but the project received little attention after the conclusion of the program. The effort to revive and optimize the design to fit within the modern muon collider complex was undertaken by a team at the University of Tennessee, with support from experts at Fermilab and Brookhaven National Lab, starting in 2024. For more details on HFOFO and the studies performed prior to the 2026 $\mu$CATALYST program, see \cite{Riggall2026}.

The MAP-era HFOFO lattice accepts muons exiting the front end with an average momentum of about 250 MeV/c. Given the ideal operating momentum for ionization cooling is around 200 MeV/c, the channel has been designed to reduce the average of the distribution from $\sim$250 MeV/c at the start to 200 at the end. The thickness and radii of the RF cavities' Be windows coarsely decrease along the channel, while the solenoid current, wedge absorber angle, and RF timing offset are reduced in finer increments. The solenoid current density begins around 94.5 A/mm$^2$ and ends around 85 A/mm$^2$, corresponding also to a reduction in the on-axis magnetic field strength. Ending the initial cooling section at 200 MeV/c optimally prepares the beam for subsequent stages of the cooling complex---though with the front-end design being rather flexible, it becomes interesting to explore versions of the HFOFO lattice with alternative momentum scaling.

\begin{figure}[!htb]
   \centering
   \includegraphics*[width=0.8\columnwidth]{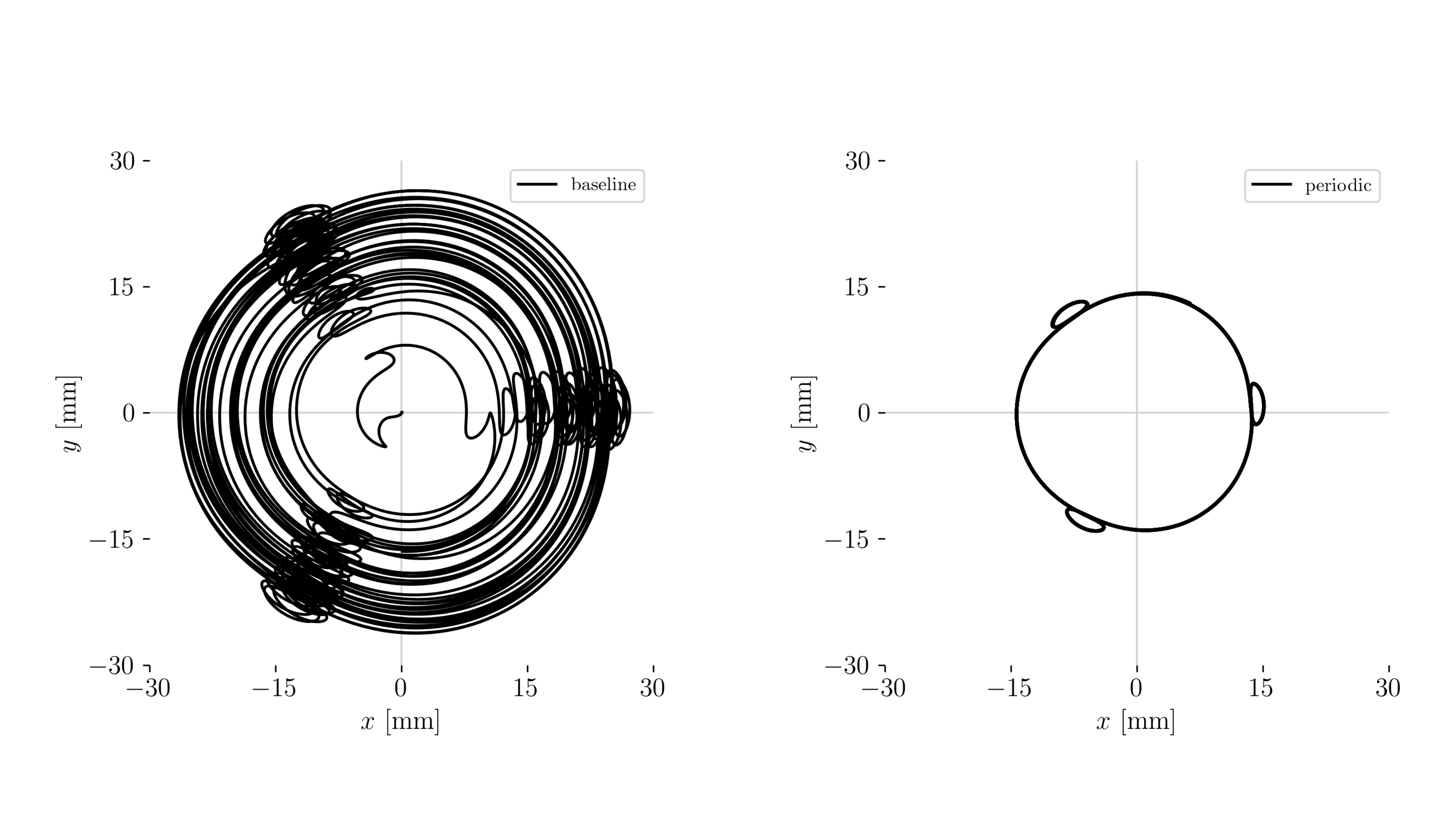}
   \caption{Reference trajectories for baseline design with momentum degradation (left) and periodic design at constant 200 MeV/c (right). Note that the periodic design does not (yet) include a matching section, hence the absence of the sawtooth behavior as the reference particle moves away from the origin.}
   \label{fig:riggall3}
\end{figure}

As the beam dynamics are highly coupled in six dimensions, adjusting the design momentum or absorber properties of the HFOFO channel requires redesigning the entire lattice. During the $\mu$CATALYST program, several versions of the HFOFO lattice with different momentum scaling and absorber geometries---as well as versions operating in vacuum or in gaseous hydrogen---were designed and studied. Of particular interest is the constant-momentum design shown in Figure \ref{fig:riggall3}, which will act as a baseline for optimization studies. Understanding the performance of this periodic lattice will be crucial to motivating more nontrivial designs in the future. The work from this summer will be extended to comparison studies aimed at ascertaining the ideal absorber configuration, design momentum, and momentum scaling scheme to maximize cooling and transmission rate in the initial cooling stage.

\section{Modeling Beam--Beam Interactions at a 10 TeV Muon Collider}\label{sec:robertson}
\byline{Peyton Robertson}{Stanford University}{SLAC National Accelerator Laboratory}

A 10~TeV muon collider will deliver the full center-of-mass energy of a collision
between fundamental particles, while suppressing the radiation that limits high-energy $e^+e^-$ colliders. We examine the beam--beam interactions in this context. Inputting design parameters specified by the  International Muon Collider Collaboration, we validate luminosity and beam--beam interactions using the WarpX~\cite{Vay2018} and GUINEA-PIG~\cite{SchultePhD} codes. 

The beam--beam simulation codes were built to model electron-positron interactions. In both WarpX and GUINEA-PIG, hard-coded electron masses are found throughout the code, sometimes implicitly in other parameters such as a classical particle radius. The goal of this work is to model beam--beam effects in the muon collider as accurately as possible, while also improving the codes so that changing the mass of the colliding particle involves only a change to the input deck, rather than the code itself. 

The quantum strength of a beam--beam interaction is characterized by the beamstrahlung parameter
\begin{equation}
\Upsilon \simeq \frac{5}{6}\,
\frac{N r_{e,\mu}^{2} \gamma}{\alpha\, \sigma_z\, (\sigma_x + \sigma_y)} ,
\label{eq:upsilon}
\end{equation}
where $r_{e,\mu}$ corresponds to the classical electron or muon radius, which depends on the particle's mass. The Lorentz factor $\gamma$ depends implicitly on the mass of the colliding particle through $\gamma=E_b/m_{e,
\mu}$, where $m_{e,\mu}$ is the mass of the particle. We modified WarpX and GUINEA-PIG to remove these implicit dependencies.

\begin{figure}[!htb]
   \centering
   \includegraphics*[width=0.8\columnwidth]{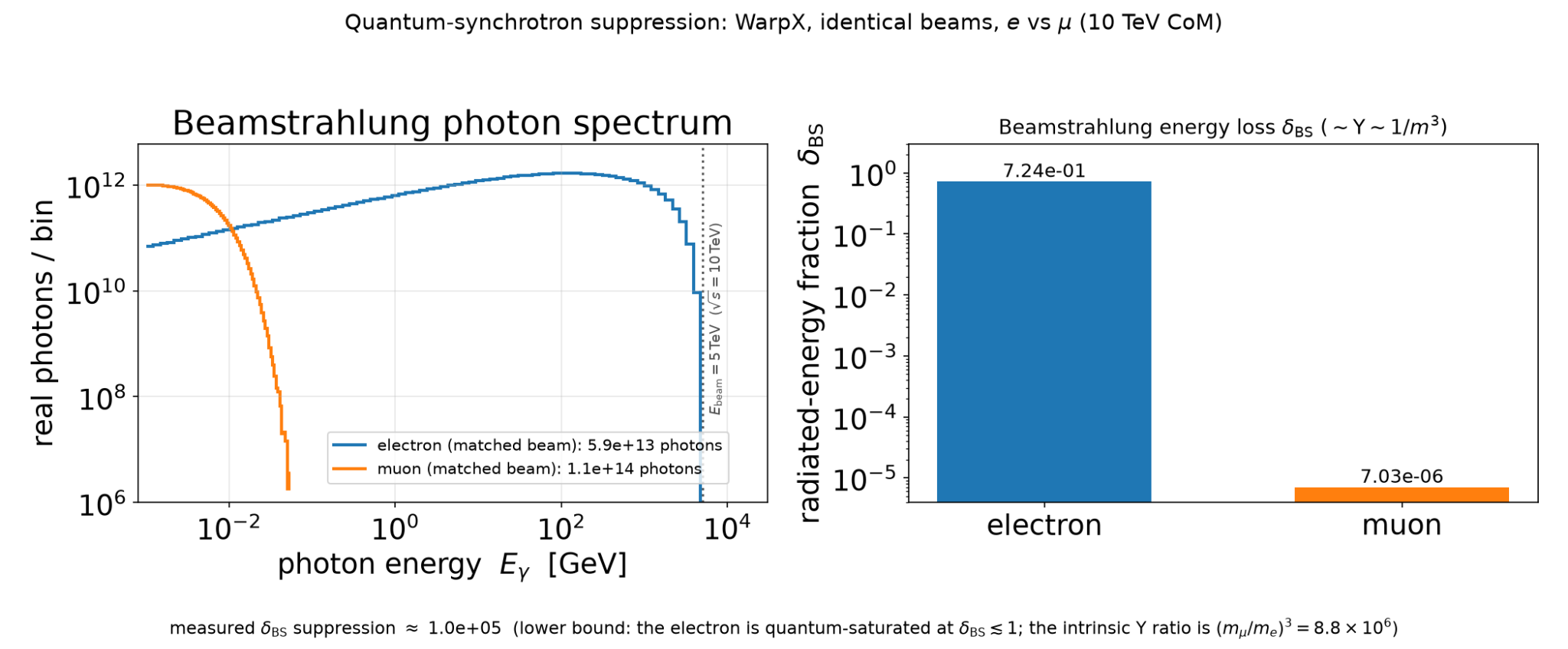}
   \caption{Left: Comparison of beamstrahlung photon spectrum for $\mu^+\mu^-$ collisions (orange line) and $e^+e^-$ collisions (blue line). Right: Bar chart comparing the total radiated beamstrahlung energy in $\mu^+\mu^-$ and $e^+e^-$ collisions, showing the appropriate scale factor of $\sim10^{-7}$.}
   \label{fig:beamstrahlung}
\end{figure}

Comparing the value of the beamstrahlung parameter for colliding $e^+e^-$ beams versus colliding $\mu^+\mu^-$ with all other quantities held fixed, we find,
\begin{equation}
\frac{\Upsilon_\mu}{\Upsilon_e} = \left(\frac{m_e}{m_\mu}\right)^{3}
\approx 1.1\times 10^{-7},
\label{eq:upsilonratio}
\end{equation}
\emph{i.e.} a suppression of $(m_\mu/m_e)^3 = 8.8\times10^{6}$. Figure~\ref{fig:beamstrahlung} shows a comparison of the beamstrahlung spectra for $e^+e^-$ and $\mu^+\mu^-$ collisions in WarpX.

\begin{figure}[!htb]
   \centering
   \includegraphics*[width=0.8\columnwidth]{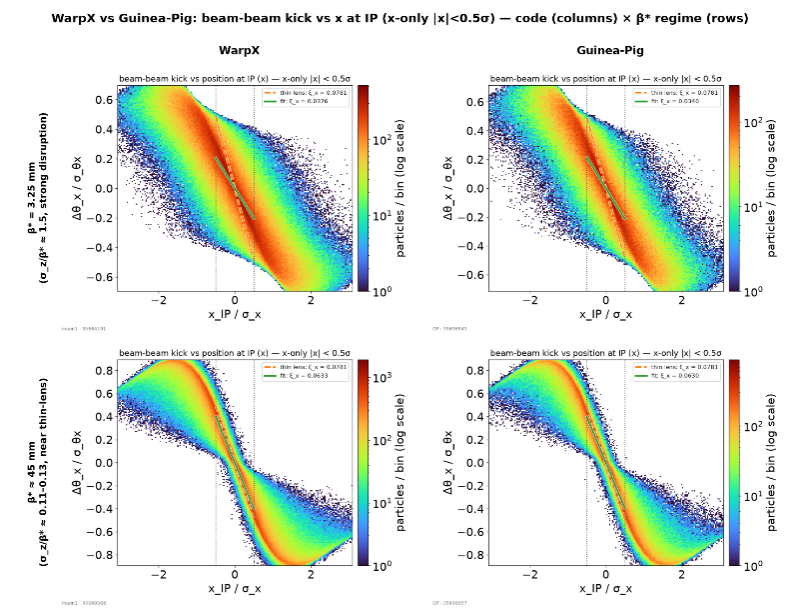}
   \caption{Comparison of the beam--beam kick experienced by muons in the colliding beams. The top row examines the case of small $\beta^{*}$ (large beam--beam parameter $\xi$) and the bottom row examines the case of large $\beta^{*}$ (small beam--beam parameter $\xi$). The left column shows simulations in WarpX and the right column shows simulations in GUINEA-PIG. The two codes agree.}
   \label{fig:mumu}
\end{figure}

Classical effects are also important in the consideration of beam--beam interactions. In circular colliders, the classical strength of the interaction is measured by the beam--beam parameter $\xi$, which for round beams is given by
\begin{equation}
\xi = \frac{r N \beta^{*}}{4\pi \gamma \sigma_0^{2}}.
\label{eq:xi}
\end{equation}
The beam--beam parameter is approximately the slope of the kick experienced by particles in the beam near the axis due to the field of the opposing bunch. If the kick is large, the resulting beam--beam tune shift will also be large, increasing the possibility that the beam's tune will cross a resonance. In that case, particles will be lost and both the beam lifetime and luminosity will decrease. A complete analysis and optimization of the beam--beam tune shift requires a complete model of the collider ring and is the subject of future work. Figure~\ref{fig:mumu} compares the beam--beam kick experienced by muons in the colliding beams for the cases of small $\beta^{*}$ (large beam--beam parameter $\xi$) and large $\beta^{*}$ (small beam--beam parameter $\xi$). In the case of large $\beta^{*}$ (small beam--beam parameter $\xi$), most particles in the beam experience a kick that depends linearly on their offset from the center. There is excellent agreement between the WarpX and GUINEA-PIG codes.

\begin{acknowledgments}
We'd like to thank all those who made this program a success: critical support from the US Department of Energy Office of Science; guidance and funding from lab and university supervisors; the USMCC organization; and the Fermilab administrative staff, providing invaluable travel and logistics support.

\end{acknowledgments}

\bibliography{mucatalyst}

@PREAMBLE{
 "\providecommand{\noopsort}[1]{}" 
 # "\providecommand{\singleletter}[1]{#1}%" 
}

@misc{P5:2023wyd,
    author = "Asai, Shoji and others",
    collaboration = "P5",
    title = "{Exploring the Quantum Universe: Pathways to Innovation and Discovery in Particle Physics}: {Report of the 2023 Particle Physics Project Prioritization Panel (P5)}",
    doi = "10.2172/2368847",
    eprint = "2407.19176",
    archivePrefix = "arXiv",
    primaryClass = "hep-ex",
    month = dec,
    year = "2023"
}

@book{NationalAcademiesofSciencesEngineeringandMedicine:2025bix,
    author = "{National Academies of Sciences, Engineering, and Medicine}",
    title = "{Elementary Particle Physics}: {The Higgs and Beyond}",
    doi = "10.17226/28839",
    isbn = "978-0-309-99333-3, 978-0-309-73277-2",
    publisher = "The National Academies Press",
    address = "Washington, DC",
    month = jun,
    year = "2025"
}

@misc{Gourlay:2026fiy,
    author = "Gourlay, S. and Mitchell, C. and Nanni, E. and Peggs, S. and Pilat, F. and Piot, P. and Rimmer, R. and Russell, S.",
    title = "{Report of the National Lab Accelerator Study Group for a Muon Collider}",
    eprint = "2611.06680",
    archivePrefix = "arXiv",
    primaryClass = "physics.acc-ph",
    reportNumber = "FERMILAB-PUB-26-0741-TD, BNL-230370-2026-TECH",
    month = nov,
    year = "2026"
}

@article{palmerbreakdowninmagneticfield,
  title = "{RF breakdown with external magnetic fields in 201 and 805 MHz cavities}",
  author = {Palmer, R. B. and Fernow, R. C. and Gallardo, Juan C. and Stratakis, Diktys and Li, Derun},
  journal = {Phys. Rev. ST Accel. Beams},
  volume = {12},
  issue = {3},
  pages = {031002},
  numpages = {13},
  year = {2009},
  month = {Mar},
  publisher = {American Physical Society},
  doi = {10.1103/PhysRevSTAB.12.031002},
  url = {https://link.aps.org/doi/10.1103/PhysRevSTAB.12.031002}
}

@inproceedings{luo:ipac2024-tupr12,
    author = {T. Luo and D. Merenich},
    title = "{Conceptual design of an 805 MHz cavity with beryllium windows and distributed coupling}",
    booktitle = {Proc. IPAC'24},
    pages = {1444--1447},
    paper = {TUPR12},
    publisher = {JACoW Publishing},
    address = {Geneva, Switzerland},
    month = may,
    year = {2024},
    issn = {2673-5490},
    isbn = {978-3-95450-247-9},
    doi = {10.18429/JACoW-IPAC2024-TUPR12},
    url = {https://indico.jacow.org/event/63/contributions/3977},
}

@misc{liu2026highpowertestintegrationdirect,
      title="{High-power Test and System Integration of Direct RF Sampling Based LLRF Control and Monitoring System for S-Band Accelerating Structures}", 
      author={Chao Liu and Ankur Dhar and Michael Hoganson and Emilio Nanni and Joseph Olszewski and Emma Snively and Sophia Morton and Thi Le and Wei-Hou Tan},
      year={2026},
      eprint={2604.01698},
      archivePrefix={arXiv},
      primaryClass={physics.acc-ph},
      url={https://arxiv.org/abs/2604.01698}, 
}

@misc{gerigk2026rfbasicsi,
      title="{RF Basics I \& II}", 
      author={Frank Gerigk},
      year={2026},
      eprint={2602.23215},
      archivePrefix={arXiv},
      primaryClass={physics.acc-ph},
      url={https://arxiv.org/abs/2602.23215}, 
}

@inproceedings{statera:ipac2024-wepr38,
    author = {Statera, M. and others},
    title = {Conceptual design of the {HTS} split coil test facility for the {Muon Collider} cooling section},
    booktitle = {Proc. IPAC'24},
    pages = {2575--2577},
    paper = {WEPR38},
    publisher = {JACoW Publishing},
    address = {Geneva, Switzerland},
    month = may,
    year = {2024},
    issn = {2673-5490},
    isbn = {978-3-95450-247-9},
    doi = {10.18429/JACoW-IPAC2024-WEPR38},
    url = {https://indico.jacow.org/event/63/contributions/4478},
}

@misc{Delahaye2019,
  author        = {Delahaye, J. P. and others},
  title         = {Muon Colliders},
  year          = {2019},
  eprint        = {1901.06150},
  archivePrefix = {arXiv},
  primaryClass  = {physics.acc-ph}
}

@inproceedings{Tanaka1996,
  author    = {Tanaka, M. and others},
  title     = {The {AGS} Accelerator Complex with the New Fast Extraction System},
  booktitle = {Proceedings of the 1996 Particle Accelerator Conference (PAC'96)},
  address   = {Minneapolis, MN, USA},
  year      = {1996}
}

@inproceedings{Bai1999,
  author    = {Bai, M. and others},
  title     = {Adiabatic Excitation of Longitudinal Bunch Shape Oscillations},
  booktitle = {Proceedings of the 1999 Particle Accelerator Conference (PAC'99)},
  address   = {New York, NY, USA},
  year      = {1999}
}

@techreport{Ng1998,
  author      = {Ng, K.-Y.},
  title       = {Introduction to Collective Instabilities---Longitudinal and Transverse},
  institution = {Fermi National Accelerator Laboratory},
  number      = {FERMILAB-TM-2053},
  year        = {1998}
}

@article{Riggall2026,
    author = "Riggall, Caroline and Neuffer, David and Stratakis, Diktys and Yonehara, Katsuya and Lee, Lawrence and Palmer, Mark and Ganesan, Rithika and Holmes, Tova",
    title = "{A Charge-Agnostic Design for 6D Muon Ionization Cooling}",
    reportNumber = "FERMILAB-CONF-26-0374-AD",
    doi = "10.18429/JACoW-COOL2025-FRA3",
    journal = "JACoW",
    volume = "COOL2025",
    pages = "FRA3",
    year = "2026"
}

@inproceedings{Al-Harthy:2026jki,
    author = "Al-Harthy, Ruaa",
    title = "{FLUKA-Based Optimization of Muon Production Target Design for a Muon Collider Demonstrator}",
    booktitle = "{32nd International Symposium on Lepton Photon Interactions at High Energies}: {Lepton-Photon 2025}",
    eprint = "2602.16672",
    archivePrefix = "arXiv",
    primaryClass = "physics.acc-ph",
    month = "2",
    year = "2026"
}

@article{fluka1,
  title="{New capabilities of the FLUKA multi-purpose code}",
  author="Ahdida, Claudia and Bozzato, Davide and Calzolari, Daniele and Cerutti, Francesco and Charitonidis, Nikolaos and Cimmino, Anna and Coronetti, Andrea and D’alessandro, GL and Donadon Servelle, Andre and Esposito, LS and others",
  journal="Frontiers in Physics",
  volume="9",
  pages="788253",
  year="2022",
  publisher="Frontiers Media SA"
}

@article{fluka2,
  title="{Overview of the FLUKA code}",
  author="Battistoni, Giuseppe and Boehlen, Till and Cerutti, Francesco and Chin, Pik Wai and Esposito, Luigi Salvatore and Fasso, Alberto and Ferrari, Alfredo and Lechner, Anton and Empl, Anton and Mairani, Andrea and others",
  journal="Annals of Nuclear Energy",
  volume="82",
  pages={10-18},
  year="2015",
  publisher="Elsevier"
}

@article{flair,
  title="{FLAIR3 -- recasting simulation experiences with the Advanced Interface for FLUKA and other Monte Carlo codes}",
  author="Donadon, Andre and Hugo, Gabrielle and Theis, Christian and Vlachoudis, Vasilis",
  journal="EPJ Web Conf.",
  volume="302",
  pages="11005",
  year="2024"
}

@inproceedings{rao2026horn,
  author = {Rao, Prateek and others},
  title = {Design and Optimization of a Horn Focusing System for Efficient Pion Capture in a Muon Collider Demonstrator},
  booktitle = {Proceedings of IPAC'26},
  address = {Deauville, France},
  year = {2026},
  pages = {WEP1349},
  doi = {10.18429/JACoW-IPAC2026-WEP1349}
}

@article{geant4,
  author = {Agostinelli, S. and others},
  title = {Geant4---a simulation toolkit},
  journal = {Nuclear Instruments and Methods in Physics Research Section A},
  volume = {506},
  pages = {250--303},
  year = {2003},
  doi = {10.1016/S0168-9002(03)01368-8}
}

@article{Vay2018,
  title = "{Warp-X: A new exascale computing platform for beam–plasma simulations}",
  volume = {909},
  ISSN = {0168-9002},
  url = {http://dx.doi.org/10.1016/j.nima.2018.01.035},
  DOI = {10.1016/j.nima.2018.01.035},
  journal = {Nuclear Instruments and Methods in Physics Research Section A: Accelerators,  Spectrometers,  Detectors and Associated Equipment},
  publisher = {Elsevier BV},
  author = {Vay,  J.-L. and Almgren,  A. and Bell,  J. and Ge,  L. and Grote,  D.P. and Hogan,  M. and Kononenko,  O. and Lehe,  R. and Myers,  A. and Ng,  C. and Park,  J. and Ryne,  R. and Shapoval,  O. and Thévenet,  M. and Zhang,  W.},
  year = {2018},
  month = Nov,
  pages = {476--479}
}

@phdthesis{SchultePhD,
    author = "Schulte, Daniel",
    title = "{Study of Electromagnetic and Hadronic Background in the Interaction Region of the TESLA Collider}",
    reportNumber = "DESY-TESLA-97-08, TESLA-97-08",
    school = "Hamburg U.",
    year = "1997"
}

\end{document}